\documentclass[11pt]{article}

\usepackage[onehalf]{paper-arxiv}
\usepackage{xfrac}
\hypersetup{
    pdfkeywords={Leadership,Corporate Culture,Conformity,Coordination Game,Organization Economics,Managerial Accounting,Information Economics},
    pdfsubject={Conformity and Leadership in Organizations}
}

\newcommand{\fb}{\mathit{FB}}

\newcommand{\tauFl}{\underline{\tau}_F}
\newcommand{\tauFh}{\overline{\tau}_F}
\newcommand{\tauLl}{\underline{\tau}_L}
\newcommand{\tauLh}{\overline{\tau}_L}
\newcommand{\head}[1]{\textnormal{\small{\textbf{#1}}}}

\graphicspath{{figures/}}

\title{How Does Corporate Culture Create Value? Conformity and the Coordination of Dispersed Information}
\author{Shunsuke Matsuno\thanks{First Draft: June 2025. University of Chicago Booth School of Business (email: {\tt{Shunsuke.Matsuno@chicagobooth.edu}}).
For helpful comments and discussions, I thank Tyler Atanasov, Li Azinovic-Yang, Tim Baldenius, Jeremy Bertomeu, Wei Cai, Jon Glover, Ilan Guttman, Eunhee Kim, Iván Marinovic, Jacopo Perego, Douglas Stevens, Sang Wu, Ran Zhao, and participants at the 2024 Columbia Accounting Theory Conference, the 2025 Hawaii Accounting Research Conference, the 2025 Kanematsu Seminar at Kobe University, the 2025 Zurich Accounting Research Workshop, and the 2025 AES Annual Conference.
This paper was previously circulated as ``Conformity and Leadership in Organizations.''
}
}

\date{December 17, 2026}

\begin{document}
\begin{titlingpage}
    \maketitle

    \begin{abstract}
        Some organizations are characterized by a conformity culture, where followers are expected to conform to their leaders' behavior. In contrast, other organizations exhibit an anticonformity culture. What drives the variation in conformity culture across organizations? This paper develops a model of leadership and conformity/anticonformity culture in organizations with dispersed information.
        The optimal culture trades off coordination gains against informational losses.
        With strategic complementarity, conformity is optimal; the degree of optimal conformity is higher when the leader has better information than the followers.
        The opposite holds with strategic substitutability, where anticonformity is optimal.
        The optimal culture achieves constrained efficiency by coordinating agents with dispersed knowledge, akin to how prices coordinate agents in decentralized markets.
        The paper further provides a microfoundation of the conformity culture by showing that it can be implemented through repeated interactions, and derives a robust culture that maximizes the organization's performance under uncertain environments.
        This paper offers an informational perspective on the origins of cultural variation across organizations.
    \end{abstract}

    \vspace{1em}

    \begin{description}
        \item[Keywords:] Leadership, Corporate Culture, Conformity, Coordination Games
        \item[JEL Classification:] D23, D82, M14, M21
    \end{description}
\end{titlingpage}

\clearpage
\epigraph{``We are half ruined by conformity; but we should be wholly ruined without it.''}{--- \textup{Charles Dudley Warner}}

\section{Introduction}\label{sec:intro}
Corporate culture is a key driver of organizational behavior and outcomes.
A growing body of research in economics, finance, and accounting examines how corporate cultural traits affect economic outcomes;
studies have shown that corporate culture affects firm performance \citep{edmansDoesStockMarket2011, guisoValueCorporateCulture2015}, corporate misconduct \citep{liuCorruptionCultureCorporate2016}, and financial reporting risk \citep{davidsonExecutivesOffthejobBehavior2015,bhandariCorporateCultureFinancial2022}.
Although these findings underscore the economic significance of corporate culture, fundamental questions remain: how does corporate culture create value, what determines the formation and persistence of distinctive cultures, and why do they vary widely across organizations?

Given the multidimensional nature of culture, I isolate a single dimension to address these questions.
Specifically, I focus on \textit{conformity}---the degree to which agents in an organization are expected to conform to established norms and directives.
In companies with a high degree of conformity, employees are expected to follow leadership's directions and adhere to organizational norms.
Conversely, some corporate cultures encourage employees to challenge leaders and organizational norms (``anticonformity'').
The notion of conformity itself is also multifaceted, depending on who/what agents in an organization conform to.
In this paper, I focus on leadership as a reference point for conformity/anticonformity.
The role of leadership in shaping these cultural dynamics is palpable: leaders not only set the tone for expected behavior but also serve as role models whose actions are referenced by followers \citep{abernethyLeadershipControlSystem2010}.

\cite{hayekUseKnowledgeSociety1945} convincingly argues that the price system serves as a mechanism to coordinate agents in decentralized markets with dispersed information.
Explicit prices, however, are scarce inside an organization.
My contribution is to present a mechanism by which culture serves as an alternative solution.
\cite{krepsCorporateCultureEconomic1990}, and more recently \cite{gortonCorporateCultureTheory2024}, argue that corporate culture is foundational for constructing the theory of the firm.
I aim to make progress on this front by analyzing a model of an organization characterized by culture and dispersed information.

In my model, the organization is led by a leader and faces a coordination problem among a continuum of followers; following \cite{angeletosEfficientUseInformation2007}, payoffs are quadratic and information is Gaussian.
Each follower performs a productive task that may exhibit strategic complementarity or substitutability.
The followers and the leader face an uncertain state that determines payoffs of actions.
The leader privately observes an informative signal about the state and moves first.
The leader thus plays two roles: she provides information to the followers and coordinates their actions.
The followers observe the leader's action and their private signals and choose their actions to maximize their payoffs.
The leader's objective may not be perfectly aligned with the organization's.

To put the stylized model into context, consider a team of engineers developing a new product.
They face uncertainty about which product will succeed.
A lead engineer first decides on an initial idea to work on, and team members subsequently explore new designs influenced by the lead engineer's initial choice.
The product that generates the highest profit corresponds to the state variable in the model.
The product development process may exhibit strategic complementarity or substitutability.
On the one hand, the team may efficiently develop a product by collaborating rather than by working independently (complementarity).
On the other, the team may benefit from diversifying its efforts and trying different approaches (substitutability).
\footnote{As another example of strategic substitutability, consider academic research. A university would like its researchers to produce high-quality research outputs. The university may benefit more if the researchers work on different topics and excel in distinct fields---certainly, no university would want all its researchers focused on the same topic.}

I model conformity (anticonformity) culture through nonpecuniary costs (benefits) that followers incur when they take actions that are different from the leader's.
When the organization exhibits conformity, followers incur costs by deviating from the leader's action.
For example, during the development of Boeing's 737 MAX, engineers reported that they felt pressured to conform to the managers' push for limiting safety tests \citep{gatesEngineersSayBoeing2019}.
In contrast, when the organization is characterized by a high degree of anticonformity, the followers react to the leader by taking actions that are different from the leader's.
For example, at Netflix, the leadership encouraged the practice of ``farm for dissent,'' in which members were expected to provide objections \citep{sullNetflixGoesBollywood2021}.
The primary goal of this paper is to characterize an optimal level of conformity that maximizes the organization's performance.

How can a conformity culture help the organization?
Since there is an externality in the followers' actions, the organization suffers from an inefficiency due to miscoordination \citep{angeletosEfficientUseInformation2007}.
Thus, there is room for a culture to improve the organization's performance by mitigating the miscoordination problem.
Yet, imposing a high degree of conformity culture would suppress the followers' valuable private information.
At the extreme, if the cost of not conforming to the leader is prohibitively high, the followers entirely disregard their own information.

To understand the tradeoff of conformity culture, I decompose the effect of conformity on the organization's performance into two channels.
Once a positive level of conformity culture is introduced, the followers increasingly mimic the leader's action to avoid the cost of not conforming (direct conformity channel).
This is beneficial for coordination.
However, there are also equilibrium consequences of conformity:
the followers' actions are more driven by the leader's action, making it easier to predict others' actions (indirect informational channel).
As a result, the followers place less weight on the leader's signal.
Thus the informational response works in the opposite direction of the direct conformity channel.

I show that conformity/anticonformity culture is always valuable---the direct benefit of conformity always outweighs the negative informational effect for a small level of conformity.
To see why the direct conformity channel dominates, note that the negative informational channel arises \textit{only because } the followers understand the direct effect of conformity and adjust their strategy accordingly.
For an increase in the level of conformity and a positive direct effect, the followers have no reason to revise their strategy to place less weight on the leader's signal, as that would increase the conformity cost.

The balance between these opposing effects determines a unique level of optimal culture.
The nature of tasks dictates whether conformity or anticonformity culture prevails: a conformity culture is optimal when there is strategic complementarity, whereas an anticonformity culture is optimal when there is strategic substitutability.
This is because a conformity (anticonformity) culture mitigates the under-coordination (over-coordination) problem.

Indeed, the optimal culture achieves constrained efficiency---the followers behave as if they commit to the efficient degree of coordination.
This is the sense in which culture can substitute for the price system in coordinating agents under dispersed information \citep{hayekUseKnowledgeSociety1945}.
In modern organizations with many agents, direct coordination is infeasible.
Eliciting all relevant information from other members is impractical.
Nor is it feasible to write contracts that account for every contingency.
This paper shows that an agent who understands the organization's culture need not worry about any of these.

The comparative statics of the optimal culture shed light on the origins of cultural variation across organizations from an informational perspective.
Under strategic complementarity, the optimal level of conformity is higher when (i) the leader's information is more precise than the followers' and (ii) the degree of strategic complementarity is higher.
Both results are intuitive.
When the leader has better information, it is better to conform more to the leader; when the degree of strategic complementarity is higher, the under-coordination problem is more severe, and thus the coordination benefit of conformity is higher.

Having established the optimal culture, I turn to the fundamental questions of how and why it might emerge and persist.
I model culture as an exogenous parameter.
This approach helps clarify how culture creates value but does not explain the process by which culture is established and sustained within organizations.
Recent empirical evidence suggests that firms communicate their culture before hiring employees \citep{huangCommunicatingCorporateCulture2026}, select employees who fit the culture \citep{dellerWhoShouldSelect2020,caiFormalizingInformalAdopting2023}, and reinforce the culture after hiring through performance evaluations \citep{dellerPromotingCoreValues2026}.
These studies suggest that the cultural parameter in my model can also be implemented and sustained through these organizational practices.

Although formally modeling these practices is beyond the scope of my paper, I  provide three variants of the baseline model to offer insights into how the culture in my model may be implemented and sustained.
First, I consider a setting where the leader and followers interact repeatedly over time.
I provide a microfoundation of the cultural parameter by showing that the organization can implement the optimal conformity culture by setting the ``budget'' of how much the followers can deviate from the leader's action over time.

Second, for a culture to emerge and persist, its members must be willing to adhere to it \citep{bicchieriGrammarSocietyNature2006,hermalinLeadershipCorporateCulture2012}.
In particular, when there is a positive level of conformity, the followers accept a ``punishment'' for deviating from the leader's action.
I extend the model to analyze when the followers accept the culture.
I identify a condition under which the followers are ex-ante better off under the optimal culture.

Third, corporate culture is persistent and difficult to change in the short run \citep{schwartzMatchingCorporateCulture1981}.
I extend the baseline model to derive a \textit{robust culture}---one that maximizes organizational performance under uncertain environments.
A key step in analyzing this problem is to derive the \textit{value of information}---how much the organization benefits from increasing the precisions of the leader's and followers' signals.
I demonstrate how a conformity culture affects the value of information in equilibrium.
The analysis reveals that the robust culture is ``conservative,'' optimized as if the organization had the least information possible.

\subsection{Related Literature}\label{subsec:related-lit}
This paper is related to the literature on leadership and corporate culture.
Leadership is extensively studied in the management literature (see, for example, \citealp{burnsLeadership1978} and \citealp{bassTransformationalLeadership2005}).
Traditionally, the majority of management studies employ qualitative methodologies to develop theories of leadership.
In contrast, I employ a formal model to analyze the role of leadership in organizations.
In particular, my paper belongs to the literature that seeks to understand leadership through the lens of economic theory (see \citealp{boltonEconomistsPerspectivesLeadership2010,hermalinLeadershipCorporateCulture2012}, for reviews).

In my paper, the leader moves first to influence the followers' actions, as in the ``leading-by-example'' model of \citet{hermalinEconomicTheoryLeadership1998}.
When there is a moral hazard problem, \citet{hermalinEconomicTheoryLeadership1998} shows that a leader can improve the organization's performance by taking a costly action to inform the followers.
\citet{rothenbergPrivateInformationPerformance2017} further studies optimal performance evaluation contracts in the leading-by-example model with moral hazard.
In contrast to these studies, I focus on coordination problems as the main source of friction in organizations, rather than moral hazard.

In the literature on the economic analysis of leadership, particularly relevant to my work are the studies that utilize coordination games to analyze leadership \citep{dewanQualitiesLeadershipDirection2008, boltonLeadershipCoordinationCorporate2013,landaCoerciveLeadership2017}.
For instance, \cite{boltonLeadershipCoordinationCorporate2013} is closely related, as it analyzes a coordination game with a leader and followers.
In their model, there is a time-inconsistency problem of the leader, who moves first but also after the followers.
They show that a ``resolute leader,'' who possesses a behavioral bias and overestimates her signal precision, can improve the organization's performance.
In my model, the leader does not face such a commitment problem.
I focus on inefficiency due to miscoordination.
My analysis of how conformity culture helps organizations thus complements their research.
\footnote{\cite{huckEndogenousLeadershipTeams2006} also consider a model where there is a follower who incurs a conformity penalty in a two-agent ``moral hazard in teams'' setting. They also do not analyze the optimal degree of conformity.}

A growing number of studies in economics formally examine the role of corporate culture \citep{vandensteenCultureClashCosts2010,gortonCorporateCulture2022}.\label{sentence:related-lit-culture}
An influential work by \cite{krepsCorporateCultureEconomic1990} advocates for the importance of formally analyzing corporate culture. One of the ideas advanced in the paper is to understand corporate culture in terms of relational contracting and multiple equilibria.
My approach to modeling corporate culture is different from the relational-contracting perspective.
Rather, my model is more closely related to economic models of social norms and peer pressure \citep{kandelPeerPressurePartnerships1992,akerlofEconomicsIdentity2000, fischerOptimalContractingEndogenous2008}.
\cite{acemogluHistoryExpectationsLeadership2015} is particularly relevant, as it shows how leaders can change dynamically evolving social norms.
My approach complements these studies by highlighting the explicit role of conformity culture in organizations when dispersed information creates a coordination problem.

Finally, the paper is related to a broader literature on coordination games.
The influential work of \citet{morrisSocialValuePublic2002} introduces a tractable framework of coordination games by showing how coordination externalities lead to inefficient use of information.
\citet{angeletosEfficientUseInformation2007} provide a general framework that synthesizes the studies that analyze the value of public and private information in coordination games.
The literature has been further extended to incorporate endogenous information acquisition \citep{hellwigKnowingWhatOthers2009}, asset pricing \citep{allenBeautyContestsIterated2006}, and dynamic externalities \citep{huoSingleJudgeSolutionBeauty2020}.
In the accounting literature, studies have shown that institutional design influences how information is communicated and utilized in coordination games.
\citet{chenUniformDiscretionaryRegimes2017} analyze how discretion in reporting affects how firms provide public information to investors; \citet{gaoKeynesianBeautyContest2008} analyzes the effect of increasing the precision of public information in stock markets; \citet{michaeliDivideInformRationing2017}, although not directly using a coordination game framework, analyzes how allowing selective communication influences aggregate information in markets.
Compared to these papers, I contribute by showing how corporate culture affects how agents collectively use information.

\section{Model of Organization with Dispersed Information}\label{sec:model}
\subsection{Setup of the Model}
As a model of an organization that engages in productive activities, I consider a stylized coordination game \citep{morrisSocialValuePublic2002,angeletosEfficientUseInformation2007}.
There is a continuum of followers (``he'') and one leader (``she'').
The leader privately observes a signal and moves first.
The followers, upon observing the leader's action and their private signals, perform a task (``action'').
The organization's profit depends on an unknown environment (``state'').
The signals that the leader and followers receive are about this state.
The organization's task may exhibit strategic complementarity or substitutability.

In the analysis below, I often need to integrate over the followers' indices to compute an aggregate variable.
As long as there is no risk of confusion, for a variable $x$ indexed by $i$, I use the convention $\int x_i\coloneq\int_{[0,1]} x_i di$ to avoid cluttered notation.

\subsubsection{Followers}
The organization is populated with a continuum of followers with a unit mass, each indexed by $i\in[0,1]$.
Each follower $i$ chooses an action $k_i\in \mathbb{R}$.
The return $\pi_i$ of the action $k_i$ is given by
    \begin{equation}
        \pi_i = -(k_i - A)^2, \quad A=(1-\alpha)\theta + \alpha K,
    \end{equation}
where $A$ is the action that maximizes the return. I call $A$ the \textit{best action}.
The best action is an affine combination of an unknown state $\theta$ and the aggregate action level $K=\int k_i$.
The state $\theta$ has a diffuse prior.
All results extend to a non-diffuse Gaussian prior at the cost of slightly more complicated expressions.

The parameter $\alpha \in (-1,1)\setminus{\{0\}}$ captures the degree of strategic complementarity ($\alpha>0$) or substitutability ($\alpha<0$).
\footnote{I impose the lower and upper bounds on $\alpha$ to ensure the existence of equilibrium.
I exclude the trivial case $\alpha=0$ for the sake of exposition.}
The parameter $\alpha$ is commonly known and exogenously given, consistent with the idea that the nature of the task is a primitive feature of the environment.\label{sentence:alpha-primitive}
When there is strategic complementarity (substitutability), the return of an action is higher when it is closer to (farther from) the aggregate action.
I use $\Pi \coloneq \int \pi_i$ to denote the aggregate return of the organization and call it the \textit{fundamentals}.

The organization is characterized by a conformity parameter $\beta \in \mathbb{R}$. Follower $i$'s payoff is given by
    \begin{equation}\label{eq:follower_payoff}
        u_i = \pi_i - \beta(k_i - k_L)^2,
    \end{equation}
where $k_L \in \mathbb{R}$ is the leader's action.
The parameter $\beta$ captures the degree of conformity/anticonformity.
When $\beta>0$, followers incur a nonpecuniary disutility when they deviate from the leader's action (``conformity culture'').
In contrast, when $\beta<0$, followers enjoy a nonpecuniary benefit from taking an action that is different from the leader's (``anticonformity culture'').
When $\beta=0$, the followers care only about the direct return $\pi_i$ (``neutral culture'').
\footnote{Social psychologists often use the term ``independence'' as a middle ground between conformity and anticonformity \citep{levineAnticonformity2010}.
I avoid this term to avoid confusion; the followers' actions have an externality, so they care about others' actions even with $\beta=0$, contrary to what the term independence might suggest.}
I interpret $\pi_i$ as the monetary profits that follower $i$'s action generates and $\beta(k_i - k_L)^2$ as a nonmonetary utility.
Importantly, the cultural parameter $\beta$ is commonly known to the leader and followers.
The main goal of this paper is to characterize the conformity parameter $\beta$ that maximizes the fundamentals $\Pi$.

The followers privately observe a signal $s_i = \theta + \varepsilon_i$, where $\varepsilon_i$ follows the normal distribution $\NN(0,\tau_F^{-1})$ with precision $\tau_F>0$ and is independent across followers.
The followers simultaneously choose their actions after observing the leader's action $k_L$, which is publicly observed, and their private information $s_i$ to maximize $\E_i u_i$, where $\E_i$ is the expectation operator conditional on $s_i$ and $k_L$.

\subsubsection{Leader}
The organization has a leader, who moves before the followers.
Before the leader takes an action, she observes a private signal $s_L = \theta + \varepsilon_L$, where $\varepsilon_L$ follows the normal distribution $\NN(0,\tau_L^{-1})$ with precision $\tau_L>0$.
The leader would like the followers to take actions that are close to the best action, but I allow for the possibility that her incentive is not completely aligned with the organization's objective.
In particular, the leader maximizes the following payoff:
    \begin{equation}\label{eq:leader_payoff}
        u_L = -\int (k_i - A - b)^2,
    \end{equation}
where $b\ge 0$ denotes the bias of the leader.
When $b=0$, the leader's objective is aligned with the organization's objective, i.e., $u_L = \Pi$. When $b>0$, the leader's preferred actions of the followers are inflated by $b$ from $A$.
One possible interpretation of such bias is the empire-building incentive, where the leader wants the followers' action levels to be higher.
The leader's bias may pose a challenge to the value of conformity culture: when the degree of conformity is high, the followers may follow the leader's biased action, which may not be optimal for the organization.

I solve for Perfect Bayesian Equilibrium.

\paragraph{Welfare Criterion}\label{para:welfare-criterion}
I focus on the optimal culture $\beta$ that maximizes the fundamentals $\Pi=-\int(k_i-A)^2$.
Unlike the ``beauty contest'' specification of \citet{morrisSocialValuePublic2002}, in which coordination is socially wasteful, I assume that coordination is valuable to the organization.
The ``beauty contest'' specification in my setting corresponds to using $-\int(k_i-\theta)^2$ as the welfare criterion.
In my setting of the organization that performs productive tasks, it is  natural to consider the fundamentals $\Pi$ as the welfare criterion.

\paragraph*{Timeline}
To summarize, the timeline of the model is as follows.
    \begin{enumerate}
        \item The state realizes.
        \item The leader privately observes the signal $s_L$ and publicly chooses $k_L$ to maximize $\E[u_L\mid s_L]$.
        \item Each follower $i$ observes the leader's action $k_L$ and privately observes the signal $s_i$.
        \item The followers simultaneously choose their actions $k_i$ to maximize $\E_i u_i$.
    \end{enumerate}

\subsection{Discussion of the Model}\label{subsec:discussion_model}
\subsubsection{Interpretation of \texorpdfstring{$\beta$}{beta}}
In the model, ``corporate culture'' is characterized by the degree of nonpecuniary benefit/cost that a follower incurs by deviating from the leader's action.
I call it nonpecuniary (or nonmonetary) benefit/cost in order to highlight the fact that it is not a monetary transfer made from the profits of the organization.
Alternatively, one may call this ``intrinsic motives'' \citep{krepsIntrinsicMotivationExtrinsic1997}, as opposed to extrinsic incentives.
Since the nonpecuniary benefit/cost is embedded in the followers' utility function rather than endogenously determined, the modeling approach is similar to that of \cite{akerlofEconomicsIdentity2000,akerlofIdentityEconomicsOrganizations2005}, who argue for the importance of nonmonetary incentives in organizations.
Social psychology research has long recognized the tendency of individuals to conform to social norms as well as the existence of anticonformity \citep{myersSocialPsychology2009}.
Drawing on social psychology and behavioral game theory, \citet{bicchieriGrammarSocietyNature2006} emphasizes the idea that a cultural norm changes the preference of agents and transforms a coordination game among agents who follow the culture.

There are several interpretations of how a conformity/anticonformity culture operates in my model.
For example, the follower may fear that the leader will ``punish'' him---say, by treating him poorly---if he deviates from the leader's action.
Such implicit punishment may be carried out by other followers as well.
If a follower does not conform to the organization's norm, his peers may treat him poorly.

Even if the leader or other followers do not seek to punish a deviator in any form, the follower may experience a sense of guilt or shame by not listening to the organization's culture.
Conversely, a follower may feel a sense of pride or satisfaction from deviating from the leader's action.
If one adopts the view that the leader actively punishes or rewards followers who do not conform, it is natural to think that the leader sets $\beta$.
\footnote{In the main model, if the leader's bias $b$ is zero, then this interpretation can be formalized: if the leader publicly sets $\beta$ at the start of the game, then the leader chooses the optimal degree of conformity identified in the analysis.}
Alternatively, if the nonpecuniary costs/benefits arise from a sense of organizational norms, then such norms can be viewed as something that naturally emerges over time.
This perspective aligns with Schein (\citeyear{scheinOrganizationalCultureLeadership2016}), who defines culture as accumulated social learning.

In my model, what matters is that the followers understand the culture and internalize it.
\citet{bicchieriGrammarSocietyNature2006} argues that people follow social norms because they believe others do so as well.
I take it as given that the followers believe other followers also understand the culture and act accordingly.
In \zcref{subsec:why_follow}, I endogenize this process and analyze when followers collectively decide to internalize the culture.

\subsubsection{Leadership}\label{subsec:leadership}
In my model, there is one agent called the ``leader.''
Why is this agent called such? There are two main reasons.
First, the agent moves first.
Second, and related, the agent's action is a focal point of the conformity culture.
The followers' tendency to carefully observe the agent's action and base their actions on it allows one to call the agent a leader.
In their survey of executives, \citet{grahamCorporateCultureEvidence2022} show that executives recognize leadership as one of the most important factors in shaping and sustaining culture.

The first-mover and reference-point roles of the leader suggest that her action may best be understood as guidance on the overall direction of action.
For example, in a retail company with many stores, the leader may be the regional manager who sets the overall policy for pricing and marketing.
Thus my interpretation of the leader's action is similar to that of \citet{boltonLeadershipCoordinationCorporate2013}, in which a leader announces a ``mission statement'' to guide the followers' actions.

\section{The Role of Conformity}\label{sec:main_analysis}
The goal of this section is to derive the optimal level of conformity in the organization.
First, I demonstrate that the organization faces a coordination problem under the neutral culture ($\beta=0$).
The properties of the model under the neutral culture are now well understood in the literature, but I summarize the results in the context of my model.
This case serves as a benchmark case for the later analysis.
Second, I derive the equilibrium strategies of the followers and the leader.
Third, I characterize the optimal level of conformity and discuss its comparative statics.

\subsection{Miscoordination Problem under the Neutral Culture}\label{subsec:neutral_culture}
Consider the case of neutral culture $\beta=0$, where followers do not care about conforming to or deviating from the leader's action.
To illustrate the issue of coordination, assume further that $s_L$ is publicly observed.
In this case, the model reduces to a standard coordination game.
In particular, the equilibrium action is the one described in \cite{morrisSocialValuePublic2002}:
\begin{equation}\label{eq:MorrisShin_eqm}
    k_{i}=w_{F}^{0}s_{i}+ w_{L}^{0} s_{L}, \quad w_F^0 = \frac{(1-\alpha)\tau_{F}}{(1-\alpha)\tau_{F}+\tau_{L}}, w_L^0=1-w_F^0.
\end{equation}

Follower $i$'s action is an affine combination of his private signal $s_i$ and the leader's signal $s_L$.
Reflecting the strategic interaction among followers, the weight $w_F^0$ diverges from the ``Bayesian weight,'' $\tau_{F}/(\tau_F + \tau_L)$.
When there is strategic complementarity ($\alpha>0$), the followers put more weight on the leader's signal than the Bayesian weight, as they want to coordinate on similar action levels.
In contrast, when there is strategic substitutability ($\alpha<0$), the followers put less weight on the leader's signal, as they want to avoid taking similar actions.

To understand the inefficiency in the organization, following \cite{angeletosEfficientUseInformation2007}, define the \textit{efficient degree of coordination} to be the weights $(w_F^\fb,w_L^\fb)$ on the private and leader's signals that maximize the fundamentals $\Pi$:\footnote{The terminology here is slightly different from \cite{angeletosEfficientUseInformation2007}. They define the optimal degree of coordination as the agents' perceived parameter value of $\alpha$, under which the fundamentals are maximized.}
    \begin{equation}\label{eq:bench_eff}
        (w_F^\fb,w_L^\fb)\coloneq\argmax_{(w_F,w_L)} - \E\left[\int(w_{F}s_{i}+w_{L}s_{L}-A)^{2}\right].
    \end{equation}
That is, the weights $(w_F^\fb,w_L^\fb)$ achieve the constrained efficient allocation under incomplete information. The solution to the problem \eqref{eq:bench_eff} is
    \begin{equation}
        w_{F}^{\fb}=\frac{(1-\alpha)^{2}\tau_{F}}{(1-\alpha)^{2}\tau_{F}+\tau_{L}}, \quad w_L^\fb = 1 - w_F^\fb.
    \end{equation}

Say that there is an \textit{under-coordination} (\textit{over-coordination}) problem when the follower's equilibrium weight on the leader's signal is lower (higher) than $w_L^\fb$.
Since $w_L^0 < w_L^\fb$ when $\alpha>0$ and $w_L^0 > w_L^\fb$ when $\alpha<0$, the nature of the coordination problem depends on the strategic nature of tasks.
The following lemma summarizes this observation and serves as a benchmark to understand the role of corporate culture:

\begin{lemma}\label{lem:neutral_culture}
    Suppose that the leader's signal is publicly observed by the followers. Under the neutral culture ($\beta=0$), the organization faces an under-coordination problem when there is strategic complementarity ($\alpha>0$) and an over-coordination problem when there is strategic substitutability ($\alpha<0$).
\end{lemma}

The lemma implies that there is room for improvement in the organization's performance by changing the followers' behavior.
This inefficiency stems from a coordination externality: each follower takes others' actions as given and ignores how relying on the leader's signal affects other followers through the aggregate action $K$.
Under strategic complementarity, moving together on the leader's signal pulls the best action $A$ toward the aggregate action $K$.
This in turn increases the benefit of placing more weight on the leader's signal, as the aggregate action $K$ positively correlates with the leader's signal.\footnote{\label{fn:welfare-criterion} Recall that in the fundamentals $\Pi$ coordination is valuable, unlike the ``beauty contest'' model of \citet{morrisSocialValuePublic2002}.}
However, this externality is not internalized by the followers, leading to under-coordination.

\subsection{Equilibrium}

\subsubsection{Signaling Equilibrium}
The leader chooses her action after observing a private signal $s_L$, so the game belongs to the class of signaling games.
As is well known, there are potentially multiple equilibria in such games \citep{choSignalingGamesStable1987}.
Throughout the main text, I focus on fully revealing equilibrium (FRE) in which the leader's action fully reveals her private information to the followers.
Given my focus on the culture that maximizes the fundamentals, it seems natural to focus on the FRE in which the leader's valuable information is fully utilized by the followers.
\footnote{\label{fn:FRE_justfication} The restriction to FRE is a standard approach in signaling games with costly actions/communications \citep{kartikCredulityLiesCostly2007}. In the leadership literature, \citet{hermalinEconomicTheoryLeadership1998} also focuses on the fully revealing equilibrium.}
Online Appendix~B.2 provides additional discussion on non-revealing equilibria and shows how culture eliminates a class of non-revealing equilibria.

\subsubsection{Followers' Equilibrium Strategy}\label{subsubsec:follower_eqm}
I derive the followers' equilibrium strategies given the leader's equilibrium strategy $\kappa:\mathbb{R}\to\mathbb{R}$, which maps $s_L$ to $\kappa(s_L)$.
In an FRE, the leader's strategy $\kappa$ is a one-to-one mapping from $s_L$ to $k_L$, so the followers can infer the leader's signal from her action.

More specifically, the first-order condition from \eqref{eq:follower_payoff} yields follower $i$'s best response given $K$:
    \begin{equation}\label{eq:follower_BR1}
        k_i = \frac{1}{1+\beta}  \E [A\mid s_i, k_L =\kappa(s_L)] + \frac{\beta}{1+\beta} k_L.
    \end{equation}
This is an affine combination of the expectation of the best action and the leader's action.
Depending on the degree of conformity $\beta$, the followers put some weight on the leader's action $k_L$.
The expression \eqref{eq:follower_BR1} does not represent an equilibrium strategy, as the right-hand side depends on $A$, which in turn depends on other followers' actions.
To derive the equilibrium, suppose that the followers' equilibrium strategy is linear in their private signal and the leader's action.
\footnote{By extending the argument of \cite{morrisSocialValuePublic2002}, it can be shown that the followers' equilibrium strategies must be linear (see Online Appendix~B for details).}
Substituting the linear equilibrium strategy into \eqref{eq:follower_BR1} and matching the coefficients yield
\begin{equation}\label{eq:follower_eqm_FRE}
    k_i=\frac{1-\alpha}{1-\alpha+\beta}\left[w_{F}^{\beta}s_{i} +w_{L}^{\beta} \E[s_L\mid k_L]\right]+\frac{\beta}{1-\alpha+\beta}k_{L},
\end{equation}
where $w_{F}^{\beta} = \frac{(1-\alpha+\beta)\tau_{F}}{(1-\alpha+\beta)\tau_{F}+(1+\beta)\tau_{L}}$ and $w_L^{\beta} = 1-w_F^\beta$.

The expression \eqref{eq:follower_eqm_FRE} shows that the followers' actions are an affine combination of their private signal, the leader's signal inferred from the leader's action, and the leader's action itself.
The weight on the leader's action is increasing in the conformity parameter $\beta$.
Naturally, when $\beta >0$ becomes larger, the followers' actions converge to the leader's action.
Therefore, a positive level of conformity helps coordination.
A high level of conformity, however, may harm the fundamentals, because the followers utilize less of their valuable information.
In an extreme case, the followers simply mimic the leader's behavior when $\beta\to\infty$.
An analogous argument applies under strategic substitutability.
Anticonformity not only encourages diversification, but also makes the leader less influential.

\subsubsection{Leader's Equilibrium Strategy}
Having characterized the followers' equilibrium response to the leader's action, I now characterize the leader's equilibrium action.
The leader chooses an action based on a conjectured followers' response, and the equilibrium condition requires that such a conjecture matches \eqref{eq:follower_eqm_FRE}.
Let $k_i = c_F s_i + c_{L,\textit{sig}} \E[s_L \mid k_L] + c_{L, \textit{beta}} k_L$ be the leader's conjecture about the followers' strategy.
The leader's action affects the followers' actions through the signaling channel ($c_{L,\textit{sig}}$) and the conformity channel ($c_{L,\textit{beta}}$).
The leader chooses her action to maximize her expected payoff \eqref{eq:leader_payoff} given the conjectured followers' response:
\begin{equation}\label{eq:leader_obj_FRE}
    \max_{k_L} - \E\left[\int ((c_F s_i + c_{L,\textit{sig}} \E[s_L \mid \kappa^{-1}(k_L)] + c_{L, \textit{beta}} k_L) - A - b)^2  \mathrel{\Big|} s_L \right],
\end{equation}
where $\kappa$ is the leader's equilibrium strategy.
\footnote{To be precise, the followers' actions are based on their conjectures about the leader's strategy, denoted by $\hat{\kappa}$.
The equilibrium condition requires that the leader's best response coincide with the followers' conjecture.}

To derive the leader's equilibrium strategy, I solve the first-order condition of the problem \eqref{eq:leader_obj_FRE}:
    \begin{equation}
        \E \left[ (1-\alpha)c_{L,\textit{beta}}(k_{L}-\theta)-b\mid s_{L}\right]=0.
    \end{equation}
Solving this equation yields the leader's equilibrium strategy:
    \begin{equation}\label{eq:leader_eqm_FRE}
        k_L = s_L + \frac{b}{(1-\alpha)c_{L, \textit{beta}}}
        = s_L + \frac{1-\alpha+\beta}{\beta(1-\alpha)} b.
    \end{equation}
The leader's action equals her posterior expectation of the state ($\E[\theta\mid s_L]=s_L$) plus a constant bias term.
As the bias $b$ increases, the leader further inflates her action when $\beta>0$.
The unbiased leader's action coincides with her posterior expectation.

Intuitively, the leader wants to induce the followers' actions $k_i$ to be close to the expected biased best action $\E[A+b\mid s_L]$.
When $\beta>0$, the leader can influence the followers' actions by inflating her action.
Since the leader's ideal point $\E[A+b\mid s_L]$ varies with her signal $s_L$, each leader type $s_L$ chooses a different action $k_L$ to induce the followers' actions to be close to her ideal point.
Under such a revealing strategy, the leader does not have an incentive to mimic the action of another type, because the leader already obtains her ideal point.
\footnote{\label{fn:kartik} A similar logic appears in \cite{kartikCredulityLiesCostly2007}, in which they analyze a standard Crawford--Sobel type cheap talk game, but with an additional assumption that some receivers are naive and take the sender's message at face value.}

\subsubsection{Summary of Equilibrium}
I summarize the equilibrium strategies of the followers and the leader in the following proposition.

\begin{proposition}\label{prop:FRE_summary}
    In the fully revealing equilibrium, the leader's and followers' strategies are given by \eqref{eq:leader_eqm_FRE} and \eqref{eq:follower_eqm_FRE}:\footnote{If $\beta=0<b$, then the second term of \eqref{eq:leader_eqm_FRE} becomes infinite, so the FRE does not exist and the statement is vacuous.
    See Online Appendix~B for more on this point.}
    \vspace{-1em}
    \begin{align*}
        k_{L} & =s_{L}+\frac{1-\alpha+\beta}{\beta(1-\alpha)}b,\\
        k_{i} & =\frac{1-\alpha}{1-\alpha+\beta}\left[w^{\beta}_{F}s_{i}+w^{\beta}_{L}\E[s_{L}\mid k_{L}]\right]+\frac{\beta}{1-\alpha+\beta}k_{L}.
    \end{align*}
\end{proposition}
With these equilibrium strategies, we can compute the fundamentals $\Pi$.

\subsection{Optimal Level of Conformity}\label{subsec:optimal-culture}
Now I derive the optimal level of conformity culture that maximizes the fundamentals.

\begin{definition}\label{def:optimal_beta}
    The \textit{optimal level of conformity}, denoted by $\beta^*$, is the value of $\beta$ that maximizes the fundamentals:
        \begin{equation}\label{eq:beta_obj}
            \beta^* \in \argmax_{\beta\ne 0} \Pi(\alpha, \beta).
        \end{equation}
\end{definition}

The optimal culture $\beta^{*}$ admits a simple closed-form formula.

\begin{theorem}[Optimal Culture]\label{thm:optimal_beta}
    The optimal level of conformity $\beta^*$ exists uniquely and is given by
        \begin{equation}\label{eq:optimal_beta}
            \beta^* =\frac{\alpha}{1-\alpha}\frac{\tau_{L}}{\tau_{F}+\tau_{L}}.
        \end{equation}
    The optimal level of conformity is positive (negative) when there is strategic complementarity (substitutability).
\end{theorem}

Theorem \ref{thm:optimal_beta} characterizes the optimal level of conformity. From \eqref{eq:optimal_beta}, it is clear that $\mathrm{sgn}(\alpha)=\mathrm{sgn}(\beta^*)$---a conformity (anticonformity) culture is optimal when there is strategic complementarity (substitutability).
A rough intuition is as follows: without conformity culture, the organization faces a miscoordination problem (Lemma \ref{lem:neutral_culture}).
When there is an under-coordination problem ($\alpha>0$), a positive level of conformity culture helps the followers coordinate more efficiently.
Alternatively, anticonformity helps mitigate over-coordination ($\alpha<0$).
However, this intuition does not explain how $\beta$ affects the information role and coordination role of the leader's action. Moreover, \eqref{eq:optimal_beta} does not depend on $b$.
Why is this the case?
Below, I explain the intuition for Theorem \ref{thm:optimal_beta} in more detail.
For the sake of discussion, I focus on the case of strategic complementarity ($\alpha > 0$); the case of strategic substitutability is analogous.

The key is to understand how $\beta$ affects the followers' equilibrium action \eqref{eq:follower_eqm_FRE}.
In particular, the conformity parameter $\beta$ operates through two channels.
The \textit{conformity channel} is the direct effect of the conformity on the followers' actions.
As $\beta$ becomes higher, the followers place more weight on the leader's action (via $\beta/(1-\alpha+\beta) k_L$) because there is a higher cost of deviating from the leader's action.
The \textit{informational channel} is the equilibrium effect of the conformity on the followers' actions, which is more subtle.
Recall that, when $\beta=0$, the weight each follower places on the leader's signal is less than the efficient weight, due to the externality problem (\zcref{lem:neutral_culture}).
When $\beta$ becomes positive, each follower believes that others put more weight on the leader's action due to the conformity motive.
But then, it becomes ``easier'' for each follower to predict the aggregate action, which in turn reduces the incentive to rely on the leader's signal to predict the state.
Indeed, the indirect effect negatively affects coordination: $\frac{\partial}{\partial\beta}w_{L}^{\beta} <0$.
This is not ideal, since the efficiency would be improved if the followers placed more weight on the leader's signal (Lemma \ref{lem:neutral_culture}).

The net effect of conformity depends on which channel dominates---the direct conformity channel which is beneficial for coordination or the equilibrium informational channel which is detrimental for coordination.
As it turns out, the direct positive coordination effect of $\beta$ always dominates the negative informational effect.
To see this, note where the negative informational effect comes from.
It arises because the conformity channel coordinates the followers' actions more closely, which is precisely the direct positive effect of conformity.
Since the negative effect is a second-order equilibrium consequence of the first-order direct effect, the direct effect dominates the indirect effect.

The preceding analysis fully clarifies the intuition for the optimal level of conformity when the leader is unbiased ($b=0$).
However, when the leader exhibits bias ($b>0$), one might conjecture that greater bias would render increased conformity costly as the leader's bias propagates to the followers' actions.
Somewhat surprisingly, this conjecture is incorrect.
A key reason is that the leader's payoff does not directly depend on her own action.
Consequently, as conformity ($\beta$) changes, the leader strategically adjusts her actions to counterbalance the impact of this change on followers' strategies.
To see this clearly, substitute the leader's equilibrium action \eqref{eq:leader_eqm_FRE} into the followers' equilibrium action \eqref{eq:follower_eqm_FRE}:
\begin{equation}
    k_i = \frac{1-\alpha}{1-\alpha+\beta}\left[w_{F}^{\beta}s_{i} +w_{L}^{\beta} s_{L}\right]+\frac{\beta}{1-\alpha+\beta}s_L + \frac{1}{1-\alpha} b.
\end{equation}
In the fully revealing equilibrium of \zcref{prop:FRE_summary}, the leader's bias raises each follower's action by $b/(1-\alpha)$, independent of the level of conformity $\beta$.
The optimal culture is therefore independent of $b$, and its only effect is reducing the fundamentals by a constant amount determined by $b$.
Thus for the remainder of the main text, I assume that the leader is unbiased ($b=0$).

\paragraph{Optimal Culture and Efficiency}
Recall that the organization is inherently beset by the inefficiency due to externality and incomplete information (Lemma \ref{lem:neutral_culture}).
Theorem \ref{thm:optimal_beta} shows that an optimal level of conformity/anticonformity culture mitigates this inefficiency.
But \textit{how much} inefficiency does optimal culture eliminate?
Actually, all of it.

\begin{corollary}[Constrained Efficiency]\label{cor:constrained_efficiency}
    At the optimal level of conformity, the efficient degree of coordination is achieved: under $\beta=\beta^{*}$, each follower's action satisfies $k_i=w_F^\fb s_i+w_L^\fb s_L$.
\end{corollary}

Carefully designed conformity/anticonformity culture solves the inefficiency arising from the information asymmetry and externality.
In particular, the followers behave as if they cooperate on and commit to how to utilize information.
Thus culture is one way to achieve the efficient allocation identified in \cite{angeletosEfficientUseInformation2007}.

\subsubsection{Comparative Statics}
The simple formula (Equation \eqref{eq:optimal_beta}) for the optimal culture $\beta^*$ allows me to analyze how the primitives of the environment affect the optimal level of conformity.
I focus on the strategic nature of the tasks that the organization performs (the degree of strategic complementarity/substitutability) and the information structure within the organization.

\begin{corollary}[Comparative Statics of $\beta^*$]\label{cor:beta_compara}
    The optimal degree of conformity is
    \begin{enumerate}
        \item increasing in $\alpha$;
        \item increasing (decreasing) in the leader's signal precision $\tau_L$  and decreasing (increasing) in the followers' signal precision $\tau_F$ when $\alpha>0$ ($\alpha<0$).
    \end{enumerate}
\end{corollary}

The first part is intuitive given the discussion after Theorem \ref{thm:optimal_beta}; under strategic complementarity ($\alpha>0$), an increase in $\alpha$ means that there is more need for coordination, and this can be achieved by a higher level of conformity.
Similarly, when $\alpha$ is negative, a higher degree of strategic substitutability leads to a higher degree of anticonformity.

The second part highlights the relationship between the information environment within an organization and corporate culture.
Consider the case of strategic complementarity ($\alpha>0$).
When the leader's signal becomes more precise, the followers rely more on the leader's signal (i.e., $\partial w_L^\beta / \partial \tau_L \ge 0$).
However, because of the externality, this is not sufficient; fundamentals improve if the followers utilize more of the leader's information.
Under the FRE, this improvement is possible by increasing the degree of conformity culture $\beta$.
The case of strategic substitutability is the opposite.

\section{How Can Culture Be Implemented and Sustained?}\label{sec:foundations-culture}
So far I have assumed that the culture characterized by $\beta$ is exogenously given.
This approach allows me to focus on deriving the optimal level of culture and showing how such culture creates value.
The model, however, does not explain how corporate culture is implemented and sustained in organizations.

Recent empirical studies provide guidance on how an organization can establish and sustain a certain culture.
First, firms can communicate culture before hiring and screen for employees with cultural fit.
\citet{huangCommunicatingCorporateCulture2026} show that firms disclose their cultural values in their job postings and that such communication is effective in attracting employees with cultural fit.
Firms can also formalize the screening process at hiring to select employees with good cultural fit \citep{campbellEmployeeSelectionControl2012,dellerWhoShouldSelect2020,caiFormalizingInformalAdopting2023}.
Second, firms can reinforce cultural norms after hiring through training and socialization \citep{ouchiConceptualFrameworkDesign1979}.
\citet{dellerPromotingCoreValues2026} analyze how firms can use subjective evaluation and promotion to reinforce cultural norms.
\citet{campbellEmployeeSelectionControl2012} also identifies coaching and mentoring as ways to align employees with the firm's culture in a decentralized credit union.
Third, \citet{grahamCorporateCultureEvidence2022} discuss how executives set the culture by setting examples, investing in cultural development, and designing internal control systems consistent with the culture.

These empirical studies offer insights into how culture in my model may be implemented and sustained in practice.
However, they do not provide a theoretical framework to understand the underlying mechanisms.
Thus I present three variants of the model, each of which analyzes a different aspect of how culture can be implemented and sustained.
Although each variant only partially addresses the issue, together they provide support for the main result of the paper based on the exogenous culture assumption.
In the remainder of this section, to simplify the discussion, I focus on the case of strategic complementarity ($\alpha > 0$).
The case of strategic substitutability ($\alpha < 0$) is analogous, and I explain any differences that need clarification.

\subsection{Implementing Culture}\label{subsec:implementing-culture}
In the baseline model, followers incur direct costs of conformity for each action, and the magnitude of these costs varies precisely with the distance from the leader's action.
I provide a microfoundation for such a preference by extending the model to a dynamic setting where the organization repeatedly performs the task.
Instead of incurring a direct cost of conformity in each period, followers are expected to act freely, as long as the total amount of deviation from the leader's action over time is within a certain limit.
The modeling draws on the idea of linking decisions in the mechanism design literature \citep{jacksonOvercomingIncentiveConstraints2007}, which shows that a mechanism linking many independent decisions can achieve better outcomes.

Specifically, suppose that a project requires the organization to perform the static game repeatedly over a horizon $[0,T]$.
Unlike the baseline model, the followers do not incur direct costs of conformity: their period-payoff is given by $\pi_{it} = - (k_{it} - A_t)^2$, where $k_{it}$ is follower $i$'s action in period $t$ and $A_t=(1-\alpha)\theta_t + \alpha K_t$ (where $K_t=\int_0^1 k_{it}\,di$) is the best action in period $t$.
The states $\theta_t$ and the signals $s_{it}$ and $s_{Lt}$ are conditionally i.i.d. across periods.

At the beginning of the game, the leader publicly sets a ``budget'' of how much the followers can deviate from the leader's action over time.
This budget may be interpreted as a cultural norm of what is considered acceptable behavior in the organization.
As long as a follower's action is within the limit, the follower does not incur any direct costs; but if the follower's deviation from the leader accumulates over time beyond the limit, the follower is punished.
Formally, the follower's actions over the course of the project must satisfy\footnote{In the case of strategic substitutability, the constraint becomes a ``quota,'' where the leadership sets a lower bound on how much the followers should deviate from the leader's action.}
\begin{equation}
    \frac{1}{T}\int_0^T (k_{it} - k_{Lt})^2\,dt \le B\text{ a.s.}
\end{equation}

The limit of deviation $B$ represents the cultural norm in the organization that the leader sets.
For example, the leader can set a strict norm by choosing a small $B$, which requires the followers to closely follow the leader's action.
When $B$ is large, the followers are free to act independently of the leader.
The followers choose their action at each point in time, taking into account the remaining budget of deviation.
More formally, each follower chooses actions to maximize the expected average payoff over the project horizon, subject to the budget constraint.
At the beginning of the project, this problem is written as
\begin{align*}
\max_{\{k_{it}\}_{t\in[0,T]}} & -\E\left[\frac{1}{T}\int^{T}_{0}(k_{it}-A_{t})^{2}dt\right]\\
\mathrm{s.t.}\quad & \frac{1}{T}\int^{T}_{0}(k_{it}-k_{Lt})^{2}dt\le B\text{ a.s.}
\end{align*}

The key observation is that the constraint can be translated into the ``shadow price'' of the deviation from the leader's action: for each $t$, follower $i$ maximizes
\begin{equation}\label{eq:shadow_price}
    -\E_{it}\left[(k_{it}-A_{t})^{2}\right]-\lambda(k_{it}-k_{Lt})^{2},
\end{equation}
where $\lambda$ is the Lagrange multiplier associated with the budget constraint.
\footnote{See the proof of \zcref{prop:budget-mech} in the Online Appendix for details.}
For example, a follower working on a project may already have departed from the leader's instructions on several occasions, because the follower believed he had a better idea than the leader.
The follower expects more disagreement in the future too.
The organization tolerates (or encourages) this kind of challenge to the leader, but it is understood that the follower should not deviate too much from the leader or else he will be punished.
Anticipating this, the follower may conform to the leader on a minor disagreement today to keep room for a more important one later.
The shadow price $\lambda$ captures the marginal cost of deviating from the leader's action.

Note that Equation \eqref{eq:shadow_price} is equivalent to the follower's payoff in the baseline model \eqref{eq:follower_payoff}, with $\lambda$ playing the role of the conformity parameter $\beta$.
This suggests that, by choosing an appropriate amount of budget $B$, the leader can implement the optimal level of conformity $\beta^*$ in the baseline model.
The following result shows that indeed an optimally set $B$ implements the optimal level of conformity $\beta^*$.

\begin{proposition}\label{prop:budget-mech}
    There is a unique $B^*$ such that the followers' equilibrium actions under the budget mechanism coincide with those in the baseline model under the optimal level of conformity $\beta^*$.
\end{proposition}

On the equilibrium path, the followers never exceed the budget $B^*$, so they do not incur any direct costs of conformity.
In this sense, the budget mechanism is a less restrictive way to implement the optimal conformity culture than imposing direct costs of conformity in each period.
By showing that the conformity culture can (under the right conditions) be interpreted as the shadow price of a less restrictive cultural norm, Proposition \ref{prop:budget-mech} provides a microfoundation for the nonpecuniary costs of conformity in the baseline model.

\subsection{Voluntary Acceptance of Culture}\label{subsec:why_follow}
Followers have to incur a nonpecuniary cost of conformity when there is strategic complementarity.
It is not clear if the followers are better off by accepting the leadership and the optimal culture.
If they are always worse off as a result of the conformity culture, then such culture is not sustainable and followers would not follow the leader.

The notion of conformity defined in relation to leadership may appear similar to the concept of authority \citep{vandensteenAuthorityPersuasion2009,vandensteenInterpersonalAuthorityTheory2010}.
A fundamental distinction between authority and leadership is that leadership is voluntary \citep{hermalinLeadershipCorporateCulture2012}.
In my model, followers accept nonpecuniary punishment (if $\beta > 0$) when deviating from the leader.
Why do they accept such leadership and culture?
For the model to offer a theory of leadership and culture, it should be able to explain why followers could benefit from voluntarily following the leader and accepting the associated culture.

To address this, I extend the baseline model by introducing a voluntary participation stage before the game begins.
At this stage, followers who know the culture of the organization collectively decide whether to join the organization or not.
Define $U(\beta) = \E[u_i;\beta]$ as the followers' ex-ante expected payoff, where I drop the subscript $i$ due to symmetry.
I compare the followers' ex-ante payoffs under the neutral culture ($\beta=0$) and the optimal level of conformity ($\beta^*$).
This is to ensure that the \textit{amount of information} in equilibrium remains constant across different cultural regimes.
Thus, any ex-ante gain from adopting conformity culture \textit{cannot} be explained by additional information provided by the leader.

The following result characterizes the conditions under which the followers are better off by accepting the leadership and the optimal level of conformity culture.
Define the followers' relative information advantage as
\begin{equation}
    \gamma_F\coloneq\frac{\tau_F}{\tau_F + \tau_L}.
\end{equation}

\begin{proposition}\label{prop:beta_improvement}
    The followers are ex-ante better off with the optimal level of conformity culture if and only if $\alpha\in (1/2,1)$ and $0 \le \gamma_F \le \overline{\gamma}_F(\alpha)$.
    The upper bound $\overline{\gamma}_F$ is increasing in $\alpha$, $\lim_{\alpha\to 1/2}\overline{\gamma}_F(\alpha) = 0$, and $\lim_{\alpha\to 1}\overline{\gamma}_F(\alpha) = 1$.
\end{proposition}

\begin{figure}[ht]
    \centering
    \caption{Contour Plot of $U(\beta^*; \alpha,\gamma_F) - U(0; \alpha,\gamma_F)$}
    \label{fig:contour_alpha_gamma}
    \scalebox{0.7}{%
        \includegraphics[alt={Contour Plot of Followers' Payoff Improvement}]{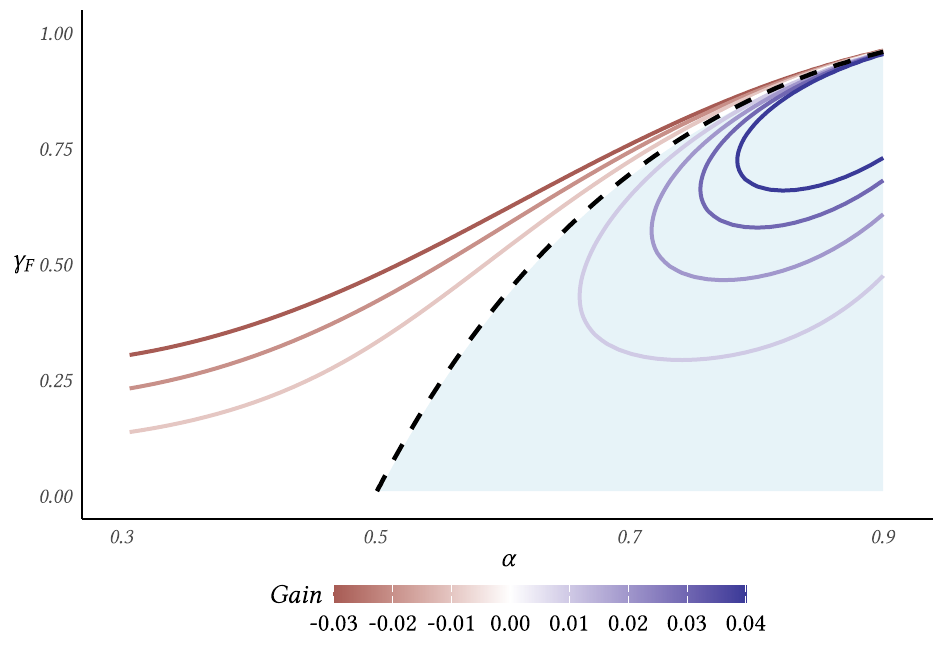}
    }
    \floatfoot{Note: The figure shows the contour plot of the followers' ex-ante payoff gain from the optimal culture $\beta^*$ over the neutral culture $\beta=0$ for different values of $\alpha$ and $\gamma_F$.
    The dashed line represents $\overline{\gamma}_F$, the boundary of the region where the followers are better off under the optimal culture.}
\end{figure}

Under strategic complementarity, the optimal level of conformity culture imposes a cost on the followers, as the followers' actions are not always the same as the leader's actions.
The proposition shows that the benefit of the optimal culture outweighs such costs when strategic complementarity is strong and the followers' signals are not too precise relative to the leader's.
Intuitively, when $\alpha$ is high, the coordination motive is strong, so the benefit of conformity is large.
However, if the followers already possess precise information, the marginal value of additional coordination induced by conformity is limited.
As $\alpha$ becomes higher, the value of the optimal culture becomes higher relative to its cost for a fixed information environment, so the upper bound $\bar{\gamma}_F$ is increasing in $\alpha$.

\zcref{fig:contour_alpha_gamma} illustrates this point.
The figure shows a contour plot of the followers' ex-ante payoff gain from adopting the optimal culture $\beta^*$ relative to the neutral culture $\beta = 0$.
The dashed line marks the break-even contour.
The figure additionally shows the contour lines for different levels of gain.
As the gain increases, the range of $(\alpha, \gamma_F)$ that delivers a high gain shrinks.
Achieving a higher gain requires both $\alpha$ and $\gamma_F$ to be larger.

Focusing on the voluntary nature of leadership, \cite{komaiLeadershipInformation2007} ask a  related question: If the leader is privately informed, and she can motivate the followers to exert more effort \citep{hermalinEconomicTheoryLeadership1998}, then what justifies granting the leader exclusive access to that information?
They compare two regimes: one in which the leader has exclusive access to information and another in which the same information is public.
They show that providing less information to the followers can be beneficial for the organization.
In my analysis, by contrast, the information environment is kept constant: the followers learn the leader's signal regardless of the culture.
The benefit of conformity culture comes from the improved coordination.
Thus, my result complements  \citet{komaiLeadershipInformation2007} by showing that the coordination motive can explain why followers voluntarily conform to the leader.

\subsection{Robust Culture and the Value of Information}\label{sec:uncertain_env}
The optimal level of conformity culture is determined by the organization's environment characterized by $(\alpha, \tau_F, \tau_L)$.
However, it is natural to think that organizations face uncertain environments, where the exact environment is unknown.
For example, the quality of the information that the leader and the followers receive may change period by period.
The formula for the optimal level of conformity \eqref{eq:optimal_beta} is not valid under such uncertainty.
The only assurance is that the prediction regarding the direction of conformity culture---complementarity (substitutability) necessitates conformity (anticonformity)---does not depend on such details.

In this section, I explore the optimal level of conformity culture when the organization faces uncertain environments.
To highlight the interesting aspects of the optimal culture under uncertainty, I focus on the uncertainty about the information structure.
\footnote{The analysis in this section easily extends to the case where the organization faces uncertainty about the strategic nature of the tasks, as long as the sign of $\alpha$ is known.}
Exploring such scenarios requires an understanding of the value of information within the organization and its interaction with corporate culture.

I extend the baseline model to the case in which the information environment parameters, $(\tau_F, \tau_L)$, are drawn from a set of possible values.
Specifically, $\tau_F\in [\tauFl, \tauFh]$ and $\tau_L\in [\tauLl, \tauLh]$, where $\tauFh\ge \tauFl>0$ and $\tauLh\ge \tauLl>0$.
The leader and the followers observe the realization of the environment.

Importantly, in determining the optimal culture, I assume that $\beta$ cannot be tailored to the realization of the environment.
I consider the conformity culture that is ``robust'' to uncertain environments.

\begin{definition}
    The \textit{robust conformity culture}, denoted by $\beta^R$, is $\beta$ that solves the following program:
        \begin{equation}\label{eq:robust_obj}
            \max_{\beta} \min_{(\tau_F, \tau_L)\in  [\tauFl, \tauFh]\times [\tauLl, \tauLh]} \Pi(\alpha, \beta, \tau_F, \tau_L).
        \end{equation}
\end{definition}

The problem \eqref{eq:robust_obj} derives the optimal level of conformity culture for the worst-case environment.
For a given set of parameters, the equilibrium strategies are the same as in the baseline model, which yields the fundamentals $\Pi$.
The formulation \eqref{eq:robust_obj} is consistent with the idea that corporate culture is a way to deal with unforeseen contingencies \citep{krepsCorporateCultureEconomic1990}.

To derive the robust culture, I analyze the \textit{value of information}---the effect of signal precision on the fundamentals.
\footnote{See \cite{uiCharacterizingSocialValue2015} for a comprehensive discussion on the value of information in coordination games.}
In particular, the interaction between the culture and the value of information plays a crucial role.

\subsubsection{Value of information}
To solve the problem \eqref{eq:robust_obj}, one needs to understand how $\tau_F$ and $\tau_L$ affect the fundamentals in equilibrium for a given $\beta$.
The case of neutral culture ($\beta=0$) is well understood \citep{morrisSocialValuePublic2002,angeletosTransparencyInformationCoordination2004,angeletosEfficientUseInformation2007}.
In particular, because followers under-coordinate in equilibrium, increasing the precision of the leader's signal always benefits the organization.
In contrast, increasing the precision of the followers' signal may harm the fundamentals by exacerbating the under-coordination problem.
The following lemma characterizes the value of information when there is a positive level of conformity culture.

\begin{lemma}[Value of Information]\label{lem:value_info}\
    \vspace{-8pt}
    \begin{enumerate}
        \item \head{The Value of the Leader's Information.}
         The leader's information is always beneficial for the organization:
            \begin{equation}
                \frac{\partial \Pi}{\partial \tau_L}(\alpha, \beta, \tau_F,\tau_L)\ge 0 ,\quad \forall (\alpha, \beta, \tau_F, \tau_L)
            \end{equation}
        \item \head{The Value of Followers' Information.}
         The followers' information is not necessarily beneficial for the organization:
            \begin{equation}\label{eq:value_of_private_info}
                \frac{\partial \Pi}{\partial \tau_F}(\alpha, \beta, \tau_F,\tau_L)\ge 0 \iff \tau_F\ge \left[\frac{\alpha-\psi}{2\alpha(1-\psi)\psi-(\alpha-\psi)}\right]\tau_{L},
                \quad
                \psi \coloneq\frac{1+2\beta}{2(1+\beta)}.
            \end{equation}
    \end{enumerate}
\end{lemma}

The first part of the lemma says that the leader's information is always valuable regardless of $\beta$.
At first, this may be somewhat counter-intuitive: strong conformity can push followers to over-coordinate, so public signals might hurt.
What this argument misses is the negative effect of conformity on the followers' \textit{strategic} reaction.
When $\beta$ becomes higher, the followers react to the leader simply because of the conformity motive, so the higher-order beliefs matter less.
In other words, the followers become ``less strategic'' as the conformity rises.
This implies that the organization's behavior is increasingly approximated by the leader's behavior.
Since the leader's problem comes down to predicting the state in a Bayesian manner (i.e., only the first-order expectation matters), any extra information for the leader is always beneficial.
\footnote{\label{fn:gao}\citet{gaoKeynesianBeautyContest2008} shows that more precise public information improves price efficiency (which does not directly value coordination) in a market where resale motives endogenously generate strategic complementarity. In my model, strategic complementarity is exogenous and coordination has value to the organization.}

The second part identifies the condition under which the precision of the private information is valuable to the organization.
When $\psi \ge \alpha$, the inequality \eqref{eq:value_of_private_info} always holds.
Since $\psi$ is increasing in $\beta$, this means that a sufficiently strong conformity culture ensures that the followers' information is always beneficial for the organization.
If the degree of conformity is not strong enough (i.e., $\psi< \alpha$), then the followers' information may be harmful for the organization (as in the standard coordination game).
Therefore, conformity helps the organization by mitigating the detrimental effect of the followers' information.

\begin{figure}[ht]
    \centering
    \caption{Contour Plot of $\Pi$}
    \label{fig:contour_Pi_info}
    \scalebox{0.7}{%
        \includegraphics[alt={Contour Plot of Pi in Precision Space}]{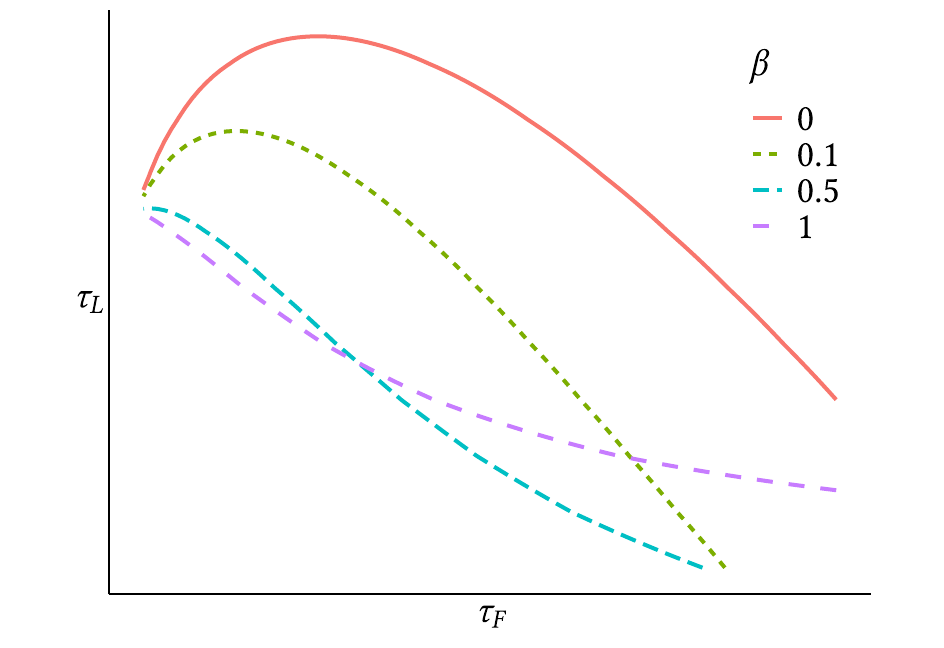}
    }
    \floatfoot{Note: The figure shows the contour plot of the fundamentals $\Pi$ with respect to the precisions of the signals $\tau_F$ and $\tau_L$. That is, each line represents the set $\{(\tau_F,\tau_L)\mid \Pi(\alpha, \beta, \tau_F, \tau_L)=\mathrm{constant}\}$. The parameter $\alpha$ is fixed at $0.7$.}
\end{figure}

Figure \ref{fig:contour_Pi_info} shows the contour plot of $\Pi$ in $(\tau_F,\tau_L)$-space to illustrate this point.
If the contours are upward sloping at some point, then increasing the precision of the followers' signal has a negative effect on the fundamentals at that point.
When $\beta=0$, this does happen when $\tau_F$ is small.
As the degree of conformity rises, the area where the followers' information is harmful vanishes.

\subsubsection{Deriving the robust culture}
Lemma \ref{lem:value_info} helps us derive the robust culture.
First, since the leader's information always helps the organization, the robust culture treats the leader's signal precision as if the lower bound $\underline{\tau}_L$ is realized.
Second, the followers' information is not necessarily beneficial for the organization, so there is a worst (i.e., fundamentals-minimizing) level of followers' signal precision $\tau_F=\tau_F^*(\beta)$ depending on the level of conformity $\beta$.
As the level of conformity rises, the followers coordinate more, so the followers' information is harmful over a smaller range of $\tau_F$.
As a result, the worst level of followers' signal precision $\tau_F^*(\beta)$ decreases in $\beta$.
Thus when the degree of conformity is sufficiently high, the worst level of followers' signal precision is the lower bound $\underline{\tau}_F$.
It turns out that this is indeed the case at the robust culture.

\begin{proposition}[Robust Culture]\label{prop:robust_beta}
    The robust conformity culture $\beta^R$ is given by
        \begin{equation}\label{eq:robust_beta}
            \beta^{R}=\frac{\alpha}{1-\alpha}\frac{\underline{\tau}_{L}}{\underline{\tau}_{F}+\underline{\tau}_{L}}.
        \end{equation}
\end{proposition}

The formula \eqref{eq:robust_beta} shows that the robust conformity culture treats the environment as if the lower bounds of the information precisions are realized.
Therefore, in a sense, the robust culture is \textit{conservative}.
\footnote{\label{fn:robust-vol} Thus going back to the discussion of voluntary acceptance in \zcref{subsec:why_follow}, \zcref{prop:beta_improvement} would apply by replacing the precisions at the conservative level (i.e., the lower bounds).}
From a normative perspective, this result offers a managerial implication for designing conformity culture in uncertain corporate environments: it is optimal to prepare for the lowest possible level of information precision.

\section{Conclusion}\label{sec:conclusion}

\subsection{Empirical Implications}\label{subsec:empirical-implications}

My model generates three sets of testable empirical predictions.
First, the main result predicts that, holding the nature of the task (i.e., $\alpha$) fixed, the organizational performance is inverted-U-shaped in the degree of conformity culture, and the optimal level is increasing in the leader's informational advantage.
Second, the analysis of the value of information (\zcref{lem:value_info}) predicts that the leader's information always improves the organizational performance, while the followers' information may be harmful under weak conformity culture.
Third, the robust culture analysis (\zcref{prop:robust_beta}) predicts that the optimal level of conformity culture is determined by the worst-case information environment.
Specifically, if the leader's information quality is exposed to a higher risk of disruption (say, in a fast-growing industry), then the organization should adopt a weaker conformity culture.
Therefore, even if the information environment for two organizations at one point in time is similar, the organization facing a more volatile environment would benefit from a weaker conformity culture.

To test these predictions, one needs to measure the primitives of the model, such as the degree of strategic complementarity, the relative precision of the leader's and followers' information, and most importantly, the degree of conformity culture.
Since many of these objects are not easily observable, laboratory experiments are likely to be the most effective way to test the predictions empirically.
For example, \citet{baeriswylPredominantRoleSignal2016} conduct a laboratory experiment of a coordination game to test how much each agent relies on a public signal and whether this reliance varies with the signal precisions and the degree of strategic complementarity.
A similar design can be used to test the predictions of my model, but now introducing varying degrees of conformity culture as treatment arms.
For example, one can modify the experiment of \citet{baeriswylPredominantRoleSignal2016} so that each follower loses points when they deviate from the public signal (i.e., the leader's action).
A less direct way to vary the pressure to conform would be to let peers express disapproval when a follower deviates from the leader's action.
In a public goods experiment, \citet{mascletMonetaryNonmonetaryPunishment2003} find that participants contribute more when their peers can assign disapproval points.
In \citet{mascletMonetaryNonmonetaryPunishment2003}, the disapproval points are not directly tied to payoffs.
Thus, one can build on this experiment to implement the budget mechanism discussed in \zcref{subsec:implementing-culture} by imposing that disapproval should be within limits.

Although the measurement of the primitives would be less accurate and the variations in the environment would be less controlled, observational data combined with field surveys can also be used to test the predictions.
Unlike outcomes in lab experiments, organizational performance measures such as profits and productivity have substantial economic significance.
For example, \citet{desseinCoordinationOrganizationDesign2022} conduct a field survey to measure the nature of the task.
They ask employees at a large retailer how important coordination with other departments is to perform well.
Thus how employees perceive the nature of the task can proxy for the degree of strategic complementarity.
For the information environment, \citet{abernethyLeadershipControlSystem2010} directly solicit how employees perceive the information structure within a firm.
Specifically, they ask profit-center managers whether they or their superiors are better able to assess the company's operational environment.
Such a survey would serve as a proxy for the relative precision of the leader's and followers' information.
Combined with analysis of the volatility of the industry, one can test the prediction of the robust culture.
To measure conformity culture, one could use internal evaluations such as ``360-degree assessments'' or public employee reviews such as those on Glassdoor.
For example, \citet{dellerPromotingCoreValues2026} study a retailer that used 360-degree assessments to evaluate how well store managers upheld the firm's values.
Employee reviews on Glassdoor offer another source of data across firms \citep{greenCrowdsourcedEmployerReviews2019,caiMeasuringOrganizationalCapital2026}.
In particular, one could examine how often employees report being pressured to conform or praised for taking a different approach from their superior.

\paragraph{Conclusion}
The model provides new insights into how corporate culture creates value.
Focusing on a single aspect of corporate culture---conformity culture---the paper shows that conformity culture can mitigate the inefficiency arising from externalities in the organization with dispersed information.
The comparative statics highlight how the optimal level of conformity culture is determined by the strategic nature of the tasks and the information environment within the organization.
Yet, conformity represents only a single dimension of corporate culture.
In practice, corporate culture is more complex and a variety of forces are at play.
Future research could explore other aspects of corporate culture; the most interesting aspects seem to be the interactions among different dimensions of culture, as different combinations of cultural characteristics could give rise to different organizational performances.
Equally interesting is how culture and other organizational design features, such as management control systems, interact to shape organizational performance.
To advance our understanding of corporate culture and its role in organizations, we need further theoretical research on how corporate culture creates value and empirical research guided by such theories.

\clearpage
    \bibliographystyle{econ-aea}
    \bibliography{Leadership}
\newpage
\appendix
\part*{\LARGE {Appendix}}
\counterwithin*{equation}{section}
\renewcommand\theequation{\thesection\arabic{equation}}

This section proves \zcref{prop:FRE_summary} and \zcref{thm:optimal_beta}.
Online Appendix~D contains the remaining proofs.
Following the convention of the literature, I assume that a law of large numbers for a continuum of independent random variables holds: $\int s_i = \theta$.
See \cite{juddLawLargeNumbers1985}, \cite{uhligLawLargeNumbers1996}, and \cite{sunExactLawLarge2006} for the discussion of this assumption.

\section{Proofs}\label{sec:appProofs}
\subsection*{Proof of \zcref{prop:FRE_summary}}
First, consider the follower's problem in the FRE.
Let follower $i$'s equilibrium strategy be $k_i=c_F s_i + c_{L,\textit{sig}}\E[s_L\mid k_L] + c_{L,\textit{beta}} k_L$.
\footnote{In the Online Appendix (Lemma~B.1), I show that the followers' equilibrium strategy is linear under mild conditions.}
The aggregate action is then $K=c_F \theta + c_{L,\textit{sig}}\E[s_L\mid k_L] + c_{L,\textit{beta}} k_L$.
Substituting this into the follower's first-order condition \eqref{eq:follower_BR1} gives
\begin{equation}
    k_i = \frac{1}{1+\beta}\left[(1-\alpha+\alpha c_F)\E[\theta\mid s_i, k_L] + \alpha
    c_{L,\textit{sig}}\E[s_L\mid k_L] + \alpha c_{L,\textit{beta}} k_L\right] +
    \frac{\beta}{1+\beta}k_L.
\end{equation}
In an FRE, $\E[\theta\mid s_i, k_L] = \sfrac{\tau_F}{(\tau_F+\tau_L)}\,s_i + \sfrac{\tau_L}{(\tau_F+\tau_L)}\,\E[s_L\mid k_L]$.
Matching coefficients yields
\begin{equation}
    c_F = \frac{1-\alpha+\alpha c_F}{1+\beta}\frac{\tau_F}{\tau_F+\tau_L}, \quad
    c_{L,\textit{sig}} = \frac{1-\alpha+\alpha c_F}{1+\beta}\frac{\tau_L}{\tau_F+\tau_L}
    + \frac{\alpha}{1+\beta}c_{L,\textit{sig}}, \quad
    c_{L,\textit{beta}} = \frac{\alpha c_{L,\textit{beta}} + \beta}{1+\beta}.
\end{equation}
Solving these equations gives $c_F = (1-\alpha)/(1-\alpha+\beta)\,w_F^\beta$, $c_{L,\textit{sig}} = (1-\alpha)/(1-\alpha+\beta)\,w_L^\beta$, and $c_{L,\textit{beta}} = \beta/(1-\alpha+\beta)$, which yields \eqref{eq:follower_eqm_FRE}.

Next, consider the leader's problem \eqref{eq:leader_obj_FRE}.
Since $c_F + c_{L,\textit{sig}} + c_{L,\textit{beta}} = 1$, substituting $k_i$ and $K$ into $k_i - A - b$ with $\E[s_L\mid k_L] = \kappa^{-1}(k_L)$ gives
\begin{align*}
    k_i - A - b &= c_F \varepsilon_i +
    (1-\alpha)\left[c_{L,\textit{sig}}(\kappa^{-1}(k_L)-\theta) +
    c_{L,\textit{beta}}(k_L-\theta)\right] - b \\
    &= c_F \varepsilon_i + (1-\alpha)(c_{L,\textit{sig}} + c_{L,\textit{beta}})(s_L -
    \theta) + D,
\end{align*}
where $D \coloneq (1-\alpha)\left[c_{L,\textit{sig}}(\kappa^{-1}(k_L)-s_L) + c_{L,\textit{beta}}(k_L-s_L)\right] - b$.
Integrating over $i$ and taking expectations conditional on $s_L$ (using $\E[\theta\mid s_L]=s_L$ and $\E[(s_L-\theta)^2\mid s_L]=\tau_L^{-1}$) yield
\begin{equation}
    \E[u_L\mid s_L] = -c_F^2\tau_F^{-1} - (1-\alpha)^2(c_{L,\textit{sig}} +
    c_{L,\textit{beta}})^2\tau_L^{-1} - D^2.
\end{equation}
Since only $D$ depends on $k_L$, $\E[u_L\mid s_L]$ is maximized at $D=0$.
On the equilibrium path, $\kappa^{-1}(k_L)=s_L$, so the signaling term vanishes and $D=0$ reduces to $(1-\alpha)c_{L,\textit{beta}}(k_L - s_L) - b = 0$.
Solving for $k_L$ with $c_{L,\textit{beta}} = \sfrac{\beta}{(1-\alpha+\beta)}$ yields \eqref{eq:leader_eqm_FRE}.

\subsection*{Proof of \zcref{thm:optimal_beta}}
Substituting the equilibrium strategies from \zcref{prop:FRE_summary} into $\Pi$ yields
\begin{equation}\label{pf_L2:Pi_beta}
    \Pi(\alpha,\beta)=-\left(\frac{1-\alpha}{1-\alpha+\beta}w_{F}^{\beta}\right)^{2}\tau_{F}^{-1}-(1-\alpha)^{2}\left(1-\frac{1-\alpha}{1-\alpha+\beta}w_{F}^{\beta}\right)^{2}\tau_{L}^{-1}-b^{2}.
\end{equation}\noeqref{pf_L2:Pi_beta}
Since the bias $b$ enters $\Pi$ independent of $\beta$, I can set $b=0$ without loss to solve $\max_{\beta}\Pi(\alpha, \beta)$.
Differentiating $\Pi$ with respect to $\beta$ gives
    \begin{equation}
        \frac{\partial \Pi}{\partial \beta} = C (\alpha \tau_L - (1-\alpha)(\tau_F + \tau_L)\beta),
    \end{equation}
where
    \begin{equation}
        C = \frac{2(1-\alpha)^{2}\tau_{F}(\tau_{F}+\tau_{L})}{\tau_{L}\{(1-\alpha+\beta)\tau_{F}+(1+\beta)\tau_{L}\}^{3}}.
    \end{equation}
This expression shows that $\Pi$ is quasi-concave in $\beta$ and $\beta^*=\frac{\alpha}{1-\alpha}\frac{\tau_{L}}{\tau_{F}+\tau_{L}}$ uniquely achieves the optimum.
Substituting $\beta^*$ into the followers' equilibrium strategies \eqref{eq:follower_eqm_FRE} yields \zcref{cor:constrained_efficiency}.

\end{document}

\maketitle

\begingroup
\setstretch{1.5}
\setcounter{tocdepth}{2}
\renewcommand{\contentsname}{Table of Contents}
\tableofcontents
\endgroup
\clearpage

\appendix
\renewcommand{\appendixpagename}{Appendix}

\counterwithin{equation}{section}
\renewcommand\theHequation{\theHsection.\arabic{equation}}

\setcounter{section}{1}

\section{Signaling Equilibrium}\label{appsec:signaling}
The main focus of this paper is fully revealing equilibrium (FRE).
However, I also discuss non-fully revealing equilibria, because they illustrate how a conformity culture helps select an equilibrium \citep{krepsCorporateCultureEconomic1990}.

I start with a general result on the followers' equilibrium strategy, which classifies the followers' equilibrium strategy depending on whether the follower holds a ``point belief'' (i.e., assigning probability one to a single value of the leader's type) or the prior belief.
The point belief is induced by a fully revealing equilibrium, while the prior belief is induced by a pooling equilibrium; however, the result below is more general and applies to \textit{any} situation in which the follower holds the point belief or the prior belief, on or off the equilibrium path.

\begin{lemma}[Unique Linear Followers' Best Responses]\label{lem_app:follower_BR_general}
    Suppose that $1+\beta > \max(0,\alpha)$.
    For any leader's action $k_L$, suppose that the followers' belief is either a point belief (i.e., $s_L=\hat{s}_L$) or the prior belief.
    Among all follower strategies that are polynomial in $s_i$, the followers' best response is unique and linear in $s_i$ and $k_L$. Furthermore, we have the following:
    \begin{enumerate}
        \item \emph{(Point belief)}
            If the followers hold the belief that $s_L=\hat{s}_L$, then the followers' unique best response is given by
            \[
                k_i=\frac{1-\alpha}{1-\alpha+\beta}\bigl[w_F^\beta s_i+w_L^\beta\hat s_L\bigr]+\frac{\beta}{1-\alpha+\beta}k_L .
            \]
        \item \emph{(Prior belief)}
            If followers keep their prior, their equilibrium play is
            \[
                k_i=\frac{1-\alpha}{1-\alpha+\beta}\E[\theta\mid s_i]+\frac{\beta}{1-\alpha+\beta}k_L.
            \]
    \end{enumerate}
\end{lemma}

Although it is standard practice to focus on linear equilibria \citep[see, e.g.,][]{angeletosEfficientUseInformation2007}, I show that the followers' best response must be linear under the mild restriction on the followers' strategies.
\footnote{In general, one needs an additional restriction to prove that the equilibrium strategy in a coordination game is linear.
The restriction to polynomials is by no means the weakest condition, but it allows a simple proof. See \cite{dewanQualitiesLeadershipDirection2008} for a discussion on another sufficient condition.}
Under the followers' linear strategies, solving for the followers' best response for a fixed leader's action and belief is straightforward.
The economic interpretation of the point-belief case is given in the main text: the followers put a weight on the leader's action and on the higher-order expectation of the state.
The case of the prior belief is even simpler: since there is no higher-order expectation, the followers simply put a weight on their private expectation of the state and on the leader's action.

I first show that the FRE is leader-optimal at the optimal culture.
This provides another strong justification for focusing on the FRE in the main text.
Then I discuss how culture changes the set of possible equilibria \citep{krepsCorporateCultureEconomic1990}.

\subsection{FRE is Leader-Optimal at the Optimal Culture}\label{subsec:FRE_leader_optimal}
In the main text, I focus on the FRE.
I argue that the FRE is the most natural equilibrium to focus on, as it conveys the most information to the followers, it is tractable, and it is the standard practice in the literature \citep[see, e.g.,][]{kartikCredulityLiesCostly2007}.
In this section, I provide a formal, strong justification for focusing on the FRE: the FRE at the optimal culture is leader-optimal across \textit{all equilibria}.

\begin{proposition}\label{prop-app:FRE_optimal}
    Under any culture $\beta$, across all equilibria (including semi-separating and pooling), the expected payoff of every leader type $s_L$ satisfies
    \begin{equation}\label{eq:thmA1_bound}
        \E[u_L \mid s_L] \le -\frac{(1-\alpha)^2}{(1-\alpha)^2\tau_F + \tau_L},
    \end{equation}
    regardless of the bias $b$.
    In the FRE of Proposition~1 at the optimal culture $\beta^*$, every leader type $s_L$ attains this upper bound.
\end{proposition}

Intuitively, the leader can induce her preferred average action by adjusting her action.
The leader might benefit from withholding some of her information if the followers would otherwise rely too heavily on her signal.
At the optimal culture $\beta^{*}$, however, the followers put the right amount of weight on the leader's action, so that the leader does not have an incentive to withhold information.
Thus the leader's action can stay fully revealing.
The result formalizes the idea that the FRE is the natural equilibrium to focus on because the goal of the paper is to derive the ``best'' culture---in the sense that it is fundamentals-maximizing---and the FRE is also the ``best'' signaling equilibrium---in the sense that it provides the most information.

This result also lets me restrict attention to the leader-optimal equilibrium.
This alternative restriction on the leader-optimal equilibrium seems natural, because the leader is the reference point of conformity in my model, and the leader is the one who moves first to ``set the standard.''
Then the focus on FRE becomes a result: FRE arises as the leader-optimal equilibrium.

\subsection{How Culture Changes the Set of Possible Equilibria}\label{appsec:culture-set-eqm}
In this section I restrict my attention to FRE and pooling equilibria.
These are two natural cases of signaling equilibria, and they are sufficient to illustrate the role of culture in equilibrium selection.

\paragraph{FRE and Conformity}
From \textup{(7)}, it is evident that the FRE does not exist if $\beta=0$ and $b>0$.
If the leader is biased ($b>0$), then her incentive to deceive the followers is simply too high under the neutral culture ($\beta=0$) to sustain an FRE.
In contrast, under a non-neutral culture ($\beta\ne 0$), the leader's action is disciplined by the possibility that the followers react to the leader's action \textit{regardless of its information content}.
To summarize:
\begin{corollary}\label{cor:FRE_existence}
    An FRE exists if and only if $\beta\ne 0$ or $b=\beta=0$.
\end{corollary}

\paragraph{Pooling Equilibrium and Conformity}
How about pooling equilibrium?
Under the neutral culture ($\beta=0$), pooling is possible regardless of $b$.
So far we have also not excluded the possibility of pooling under a non-neutral culture ($\beta\ne 0$).

In a pooling equilibrium, the followers react to the leader's action only because of a conformity culture.
Thus under the neutral culture $\beta=0$, the followers effectively ignore the leader's action; this in turn guarantees that the leader does not have an incentive to deviate.
The converse is also true: if a pooling equilibrium exists, then the culture should be neutral.
This is because, as I have discussed, under a non-neutral culture ($\beta\ne 0$), the followers put a nonzero weight on the leader's action, which does not contain any information.
Therefore, some leader types always have an incentive to deviate from the pooling equilibrium and lead the followers to take actions that are preferable to the leader.

The following proposition summarizes the above discussion:

\begin{proposition}\label{prop:pooling}
    Suppose that the leader takes a constant action $k_L=\overline{k}_L$.
    Suppose that the followers hold the prior belief upon observing an off-path leader's action $k_L\ne \overline{k}_L$.
    Then the pooling equilibrium exists if and only if $\beta = 0$.
\end{proposition}

In a pooling equilibrium, the leader takes a fixed action, so we must specify the followers' off-path belief after observing an off-path leader's action.
Here I have adopted the simplest and seemingly most natural specification: the followers hold the prior belief for any off-path leader's action.
I note that this is not the only possible specification of off-path beliefs.
For example, one can also assume that the followers' off-path belief does not depend on the leader's action.
\footnote{See for example \citet{mailathBeliefBasedRefinementsSignalling1993} for a relevant discussion of off-path beliefs in signaling games.}
Since I do not intend to provide a comprehensive characterization of all possible signaling equilibria, I simply adopt the above straightforward specification of off-path beliefs.

\subsubsection{FRE vs Pooling Equilibrium}\label{para:FRE_vs_pooling}
The idea that culture serves as an equilibrium selection device echoes the insight of \cite{krepsCorporateCultureEconomic1990}.
Table \ref{tab:signaling_eqm} summarizes the conditions under which an FRE or a pooling equilibrium exists.
Introducing a conformity culture ($\beta \ne 0$) eliminates the possibility of pooling equilibrium, regardless of the leader's bias ($b$).
Intuitively, the problem with the neutral culture is that the leader's action does not have direct influence on the followers' actions and thus acts as a ``cheap talk'' message.
As in the standard cheap talk models, a pooling equilibrium always exists because the leader's action lacks credibility.
Moreover, when the leader is biased ($b>0$), the leader's incentive to manipulate the followers' beliefs is too strong to sustain the FRE.

Once a conformity culture is introduced, however, the leader's action has a direct influence on the followers' actions.
The leader can always ``break'' the pooling by changing her action to induce the followers to take actions that are preferable to the leader; this in turn ensures that pooling equilibrium does not exist.

\begin{table}[ht]
    \centering
    \caption{Signaling Equilibria and Culture}
    \label{tab:signaling_eqm}
    \begin{tabular}{ccc}
    \toprule
     & $\beta=0$ & $\beta\ne0$ \\
    \midrule
    $b=0$ & Pooling, FRE & FRE \\
    $b>0$ & Pooling & FRE \\
    \bottomrule
    \end{tabular}
\end{table}

\subsection{Beyond FRE and Pooling Equilibria}\label{subsec_app:semi-sep}
As in the signaling models of \cite{kartikCredulityLiesCostly2007}, a semi-separating equilibrium may exist in my model, but its characterization is difficult.
Analyzing semi-separating equilibrium in my model would be an interesting endeavor on its own that is beyond the scope of this paper. For example, \citet{guttmanRationalExpectationsTheory2006} focus primarily on a semi-separating equilibrium and identify an interesting implication of the equilibrium for financial reporting. Like my paper, they also do not attempt to characterize all possible signaling equilibria.

Instead of formally analyzing semi-separating equilibria, I provide a heuristic discussion of how the semi-separating equilibrium may affect the main result of the paper.
First, note that achieving constrained efficiency as in Corollary~1 requires full revelation.
To see why, note that if there is a set of leader types that are pooled, then the followers cannot learn the leader's information for those types.
Since the leader's information contributes to the fundamentals ($\tau_L>0$), the best attainable fundamentals under such a pooling is strictly lower than the best attainable fundamentals under full revelation.

Although achieving constrained efficiency is impossible under a non-fully revealing equilibrium, culture can nevertheless improve fundamentals.
The coordination problem of Lemma~1 still arises, regardless of the information contained in the leader's action (as long as it is not uninformative): whenever followers combine dispersed private signals with an informative public action from the leader, they under-coordinate under strategic complementarity ($\alpha > 0$) and over-coordinate under strategic substitutability ($\alpha < 0$).
Holding the information conveyed by the leader's action fixed, starting from a neutral culture ($\beta = 0$) where each follower's action is privately optimal, a small increase in conformity ($\beta > 0$) when $\alpha > 0$---or anticonformity ($\beta < 0$) when $\alpha < 0$---generates a coordination gain that strictly improves fundamentals.

Again, I caveat that this argument is merely a heuristic one.
Since it is difficult to construct a semi-separating equilibrium explicitly (or to understand the set of all possible semi-separating equilibria), I cannot formally analyze the exact extent to which culture improves fundamentals under a semi-separating equilibrium.
I leave this as an interesting avenue for future research.

\clearpage

\section{Extensions}\label{appsec:extensions}
I consider two additional extensions of the baseline model.
First, I consider the possibility that coordination has only private value and does not benefit the organization.
In the main analysis, I focus on the case where coordination affects the organization's performance.
This seems to be a natural assumption in organizations that perform productive tasks.
That said, it may also be plausible that followers try to guess others' actions, even though doing so does not contribute to the organization's performance.
For example, consider a financial institution where individual traders are responsible for making trading decisions.
Traders may believe that the market is driven by the investment decisions of other traders, much like Keynes's classic beauty contest.
Alternatively, they may believe that they can ``stand out'' in the firm by making a unique investment that is different from others.
Either way, such externalities may be purely private and wasteful to the organization.
\footnote{As another example, consider a research community. Researchers wish to write a paper that discovers a new idea (i.e., close to the unknown state variable). At the same time, they may engage in beauty contests, where they try to write a paper on a topic that is popular among other researchers, possibly because they believe that such papers are more likely to be published. Once a paper is written and knowledge is disseminated, the publication outcome would be less important, if not irrelevant, for welfare.}

Second, I consider a more general specification of the leader's objective.
In the baseline specification, even though the leader's preference can be misaligned with the organization's, the optimal level of conformity culture does not depend on the bias.
In a more general specification, I show how the leader's bias restricts the value of conformity.

\subsection{Coordination Only Has Private Value}\label{appsec:private-coordination}
In the main model, the degree of coordination matters for the performance of organizations.
This is consistent with the interpretation that $\alpha$ represents the strategic nature of the tasks that the organization performs.
An alternative case is where the organization does not care about the degree of coordination: the organization's objective is to minimize the distance between each follower's action and the unknown state.\footnote{In such a scenario, the parameter $\alpha$ may also be interpreted as corporate culture. When $\alpha$ is positive, the organization's culture is that the followers would like to behave similarly.}

What is the optimal degree of conformity culture when the coordination only has private value and does not contribute to the fundamentals?
To address this question, I modify the model as follows.
First, the organization's objective is to maximize
\begin{equation}
    \Pi^P \coloneq -\int (k_i - \theta)^2.
\end{equation}
Second, the leader with bias $b \ge 0$ maximizes
\begin{equation}
    u_L^P \coloneq -\int (k_i - \theta - b)^2.
\end{equation}
The followers' payoff and the remaining elements of the model are the same as in the main model. I denote the optimal degree of conformity under the modified objective as $\beta^P$:
\begin{equation}
    \beta^P = \argmax_{\beta} \Pi^P(\alpha, \beta).
\end{equation}

The key tension in this model is that, in general, followers over-coordinate (under-coordinate) when there is strategic complementarity (substitutability) in the absence of conformity (anticonformity) culture.\footnote{See Section~3.1 of the main text for comparison.}
This is because the followers try to predict and adjust to other followers' actions, even though such activity is wasteful for the organization.
Therefore, in light of the intuition for Theorem~1, it is natural to expect that the optimal level of conformity culture is negative (positive) when there is strategic complementarity (substitutability). The following proposition confirms this intuition.

\begin{proposition}\label{prop:app_optimal_beta_P}
    The optimal level of conformity culture $\beta^P$ exists and is given by
    \begin{equation}\label{eq:app_optimal_beta_P}
        \beta^P = -\alpha \frac{\tau_L}{\tau_F + \tau_L}.
    \end{equation}
\end{proposition}

Combined with the main result (Theorem~1), this result shows that the optimal level of conformity culture is determined to solve the coordination problem that the organization is facing.
Consider the case of strategic complementarity ($\alpha > 0$).
In the baseline model, the organization suffers from the under-coordination problem. The optimal culture is a conformity culture that helps the followers coordinate more effectively.
In the present model, the organization does not care about the degree of coordination.
The optimal culture is an anticonformity culture that helps the followers avoid over-coordination.

The following comparative statics are immediate from \eqref{eq:app_optimal_beta_P}.

\begin{corollary}\label{cor:app_beta_P_compara}
    The optimal level of conformity culture $\beta^P$ is
    \begin{enumerate}
        \item decreasing in $\alpha$;
        \item decreasing (increasing) in the leader's signal precision $\tau_L$ and increasing (decreasing) in the followers' signal precision $\tau_F$ when $\alpha > 0$ ($\alpha < 0$).
    \end{enumerate}
\end{corollary}

The first part of the comparative statics is straightforward.
Since the followers over-coordinate in the absence of $\beta$, anticonformity is optimal. When there is strategic complementarity ($\alpha > 0$), a higher value of $\alpha$ amplifies the inefficiency caused by over-coordination.
To mitigate this over-coordination, the optimal degree of anticonformity (the negative of $\beta^P$) increases.
The second part is also intuitive.
Suppose that the leader's signal becomes more precise.
In this case, the followers place more weight on the leader's signal, further exacerbating the over-coordination problem.
Thus, the optimal level of anticonformity should be higher.

\subsection{Leader's Bias: Alternative Specification}\label{appsec:leader_alt}
Now I return to the main model where coordination directly affects the fundamentals.
In the main model, the leader's objective (2) is modeled in the simplest way to capture a possible bias.
This specification yields a rather counter-intuitive result: the leader's bias does not affect the optimal level of conformity culture (see (8)).
However, this result does not hold in general.
In this section, I explore an alternative specification of the leader's bias and discuss how the bias and conformity interact.
For the sake of exposition, I focus on the case of strategic complementarity ($\alpha > 0$).

In particular, I extend (2) so that the leader's payoff directly depends on her own action as well: let the leader's objective be
\begin{equation}\label{eq:app_leader_payoff_omega}
    \hat{u}_L = -(1-\omega)\int (k_i - A - b_F)^2 - \omega (k_L - A - b_L)^2.
\end{equation}
The leader would like to minimize the distance between her action and the preferred action $A$ as well. The parameters $b_F \ge 0$ and $b_L \ge 0$ capture the leader's degree of bias for the followers' actions and the leader's action, respectively.
The weight $\omega \in [0,1]$ measures how much the leader cares about the loss from her own action. When $\omega = 0$, the expression reduces to the baseline one (2).

With this specification, it can be shown that the followers' actions become more biased as the leader's bias increases (see Section~\ref{appsec:additional-proofs}).
In other words, the leader's incentive to bias her action is stronger as the followers put more weight on the leader's action.
To see this, consider the extreme case, $\omega = 1$, where the leader cares only about her action being close to $A + b_L$. In that case, the leader's action is $k_L = \E[A \mid s_L] + b_L$.\footnote{Note that, since $A$ depends on the aggregate action $K$, which in turn depends on $k_L$, this expression does not represent an equilibrium.}
When the degree of conformity is higher, the followers' actions are biased by an amount on the order of $b_L$ (see Section~\ref{appsec:additional-proofs}).
When $b = b_F = b_L$, increasing the degree of conformity is more costly when $b$ is higher. As a result, the degree of optimal conformity is decreasing in $b$. This observation is summarized in the following.\footnote{When $b_F \ne b_L$, optimal conformity need not be monotone in either bias alone and can exceed the baseline level. For instance, when $b_F = 0 < b_L$ and $\omega$ is small, stronger conformity amplifies the leader's loss from distorting the followers' actions, which can lower her equilibrium distortion enough that the induced bias loss falls with $\beta$ and raises optimal conformity.}

\begin{corollary}\label{cor:app_leader_alt}
    Suppose that $\alpha > 0$ and the leader's payoff is given by \eqref{eq:app_leader_payoff_omega} with $\omega \in (0,1]$ and $b = b_F = b_L \ge 0$. Any optimal level of conformity culture is strictly decreasing in $b$: for any $b_2 > b_1 \ge 0$, every maximizer at $b_2$ is strictly smaller than every maximizer at $b_1$. In particular, whenever $b > 0$, every optimal degree of conformity is strictly lower than in the baseline model.
\end{corollary}

\begin{figure}[ht]
    \centering
    \caption{Optimal $\beta$ with Alternative Leader's Objective}
    \label{fig:app_beta_bias}
    \scalebox{0.7}{%
        \includegraphics[alt={The Leader's Bias and Optimal Conformity Culture}]{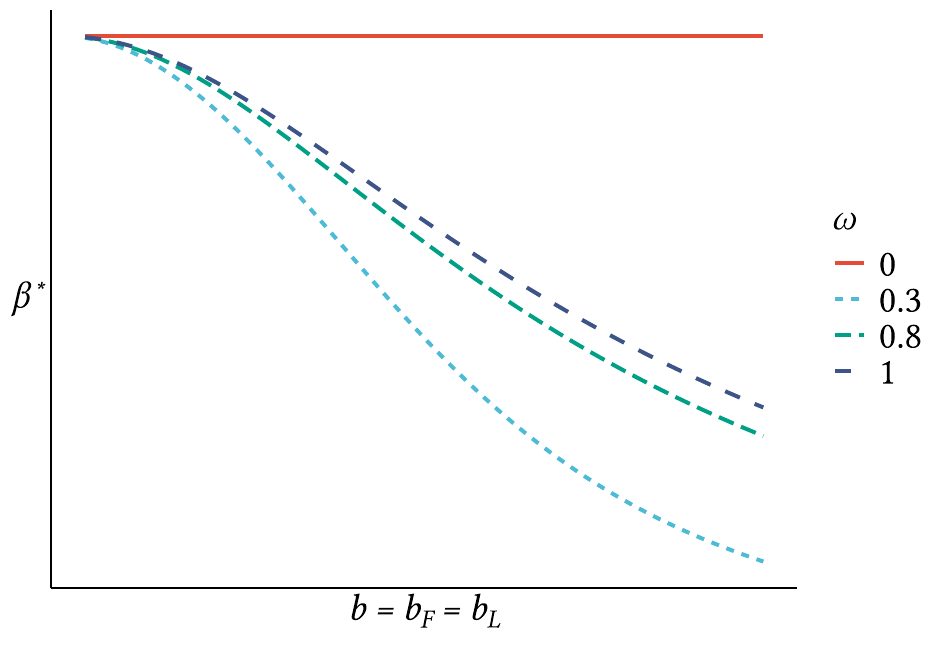}
    }
    \floatfoot{Note: The figure shows the optimal degree of conformity as a function of the leader's bias $b = b_F = b_L$ under the alternative leader's preference, \eqref{eq:app_leader_payoff_omega}. Each line corresponds to a different value of $\omega$ as indicated in the legend. The other parameters are set to $\alpha = 0.6$, $\tau_F = \tau_L = 1$.}
\end{figure}

Figure~\ref{fig:app_beta_bias} illustrates this result. It plots the optimal degree of $\beta^*$ as a function of bias $b$, where $b = b_F = b_L$.
When $\omega = 0$, the model is the same as the baseline case.
As I have shown, the optimal degree of conformity does not depend on the bias. However, when $\omega$ is nonzero, $\beta^*$ is decreasing in the bias.
This figure also suggests that $\beta^*$ is not monotone in $\omega$, as $\omega$ enters the leader's strategy in a nonlinear and non-monotone way.

\clearpage

\section{Additional Proofs}\label{appsec:additional-proofs}
This section provides the proofs of the results in Sections~\ref{appsec:signaling} and~\ref{appsec:extensions}, as well as proofs omitted from the main text.

\subsection*{Proof of \zcref{lem_app:follower_BR_general}}
\step{Step 1. Linearity}
Fix the leader's action $k_L$ and the followers' belief.
Since follower $i$'s expected payoff is strictly concave in $k_i$, the first-order condition (4) gives
\begin{equation}\label{eq:app_follower_foc}
    (1+\beta)k_i = (1-\alpha)\E_i[\theta] + \alpha\E_i[K] + \beta k_L.
\end{equation}
Let $k(s_i)$ be the followers' strategy.
We need to prove that $k$ is linear.
By the linearity of expectations and the conditional independence, $\E_i[K] = \E_i\bigl[\int k(s_j)\bigr] = \E_i[k(s_j)]$ for any $j\ne i$.

Observe that we can write $\E_i[\theta] = \gamma s_i + (1-\gamma)\hat s_L$, where $\gamma\in (0,1]$ depends on the followers' belief.
Under the point belief (part 1 of the lemma), $\gamma = \tau_F/(\tau_F+\tau_L)$.
Under the prior belief (part 2), $\E_i[\theta] = s_i$ and thus $\gamma = 1$.
In either case, under follower $i$'s posterior, $s_j \sim \mathcal{N}\big(\E_i[\theta], \mathrm{Var}_i(s_j)\big)$, where $\mathrm{Var}_i(s_j)$ is the variance independent of $s_i$.
Now suppose that $k$ is a polynomial of degree $n$ with leading coefficient $a_n\ne 0$.
Expanding $s_j$ around $\E_i[\theta]$ gives $\E_i[k(s_j)]$ as a polynomial in $s_i$ with leading term $a_n\gamma^n s_i^n$.

Suppose toward a contradiction that $n\ge 2$.
Matching the coefficients on $s_i^n$ in \eqref{eq:app_follower_foc} gives
\[
    (1+\beta-\alpha\gamma^n)a_n = 0 .
\]
Now note that $\alpha\gamma^n \le \max(0,\alpha) < 1+\beta$ by $0<\gamma\le 1$.
This implies that $a_n=0$, a contradiction.

\step{Step 2. Equilibrium Strategy}
Write $k_i = c_F s_i + c_0$, where $c_0$ does not depend on $s_i$.
Then $K = c_F\theta + c_0$, and \eqref{eq:app_follower_foc} becomes
\[
    (1+\beta)(c_F s_i + c_0)
        = (1-\alpha+\alpha c_F)\bigl[\gamma s_i + (1-\gamma)\hat s_L\bigr] + \alpha c_0 + \beta k_L .
\]
Matching the coefficients on $s_i$ and the constant terms yields
\[
    (1+\beta-\alpha\gamma)\,c_F = (1-\alpha)\gamma, \qquad
    (1-\alpha+\beta)\,c_0 = (1-\alpha+\alpha c_F)(1-\gamma)\hat s_L + \beta k_L .
\]
These equations determine $(c_F, c_0)$ uniquely.
Under the point belief, they coincide with the coefficient equations in the proof of Proposition~1 in the main text (with $\hat s_L$ in place of $\E[s_L\mid k_L]$), whose solution is
\[
    c_F = \frac{1-\alpha}{1-\alpha+\beta}\,w_F^\beta, \qquad
    c_0 = \frac{1-\alpha}{1-\alpha+\beta}\,w_L^\beta\hat s_L + \frac{\beta}{1-\alpha+\beta}\,k_L.
\]
Under the prior belief, $\gamma = 1$ gives $c_F = \frac{1-\alpha}{1-\alpha+\beta}$ and $c_0 = \frac{\beta}{1-\alpha+\beta}k_L$, which yields the strategy in part~2.

\subsection*{Proof of \zcref{prop-app:FRE_optimal}}
Fix a leader type $s_L$.
At $\beta^*$, follower $i$'s action (under FRE) is $k_i^* = w_F^\fb s_i + w_L^\fb s_L + b/(1-\alpha)$.
For any strategy profile, write $r_i = k_i - A - b$, and let $r_i^*$ denote this residual under $k_i^*$.
Since $k_i - A = (1-\alpha)(k_i - \theta) + \alpha(k_i - K)$,
substituting $(w_F^\fb, w_L^\fb)$ yields
\[
    \E\!\left[\int (r_i^*)^2 \mathrel{\Big|} s_L\right]
    = \frac{(w_F^\fb)^2}{\tau_F} + \frac{(1-\alpha)^2 (w_L^\fb)^2}{\tau_L}
    = \frac{(1-\alpha)^2}{(1-\alpha)^2\tau_F + \tau_L}.
\]

Now consider any equilibrium strategies of the leader and the followers.
Using $r_i-r_i^* = (k_i-k_i^*)-\alpha\int (k_j-k_j^*)$, we have
\begin{align*}
    \int r_i^*(r_i - r_i^*)
    &= \int \bigl[w_F^\fb\varepsilon_i + (1-\alpha)^2 w_L^\fb\varepsilon_L\bigr](k_i-k_i^*) \\
    &= \frac{(1-\alpha)^2}{(1-\alpha)^2\tau_F + \tau_L} \int (\tau_F\varepsilon_i +
    \tau_L\varepsilon_L)(k_i-k_i^*) \\
    &= \frac{(1-\alpha)^2(\tau_F + \tau_L)}{(1-\alpha)^2\tau_F + \tau_L} \int (\E[\theta \mid
    s_i, s_L] - \theta)(k_i-k_i^*).
\end{align*}
Taking expectations conditional on $s_L$ gives (note $k_i - k_i^*$ is determined by $(s_i, s_L)$)
\begin{align*}
    \E\!\left[\int r_i^*(r_i - r_i^*) \;\Big|\; s_L\right]
    &= \frac{(1-\alpha)^2(\tau_F + \tau_L)}{(1-\alpha)^2\tau_F + \tau_L}
        \int \E\!\left[\,\E\!\left[(\E[\theta \mid s_i, s_L] - \theta)(k_i - k_i^*) \;\Big|\; s_i,
        s_L\right] \Big|\; s_L\,\right] di \\
    &= \frac{(1-\alpha)^2(\tau_F + \tau_L)}{(1-\alpha)^2\tau_F + \tau_L}
        \int \E\!\left[\,(k_i - k_i^*)\underbrace{\E\bigl[\E[\theta \mid s_i, s_L] - \theta \mid
        s_i, s_L\bigr]}_{=0} \;\Big|\; s_L\,\right] di
    = 0.
\end{align*}
Since $u_L = -\int r_i^2$, expanding $\int r_i^2 = \int (r_i^*)^2 + 2\int r_i^*(r_i - r_i^*) + \int (r_i - r_i^*)^2$ and taking $\E[\cdot\mid s_L]$ gives
\begin{align*}
    \E[u_L \mid s_L]
    &= -\E\!\left[\int r_i^2 \mathrel{\Big|} s_L\right] \\
    &= -\E\!\left[\int (r_i^*)^2 \mathrel{\Big|} s_L\right]
        - 2\,\underbrace{\E\!\left[\int r_i^*(r_i - r_i^*) \mathrel{\Big|} s_L\right]}_{=0}
        - \E\!\left[\int (r_i - r_i^*)^2 \mathrel{\Big|} s_L\right] \\
    &= -\frac{(1-\alpha)^2}{(1-\alpha)^2\tau_F + \tau_L}
        - \E\!\left[\int (r_i - r_i^*)^2 \mathrel{\Big|} s_L\right]
        \le -\frac{(1-\alpha)^2}{(1-\alpha)^2\tau_F + \tau_L}.
\end{align*}
As the equality is achieved at $\beta^*$ (where $r_i = r_i^*$), the FRE is a leader-optimal equilibrium.

\subsection*{Proof of \zcref{prop:pooling}}
Once the followers observe $\overline{k}_L$, by Bayes' law, the followers hold the prior belief.
Off the equilibrium path, the followers also hold the prior belief.
By \zcref{lem_app:follower_BR_general} (part~2) and $\E[\theta \mid s_i] = s_i$, the followers' equilibrium strategy after any $k_L \in \mathbb{R}$ is
\[
    k_i = \frac{1-\alpha}{1-\alpha+\beta}\,s_i + \frac{\beta}{1-\alpha+\beta}\,k_L .
\]
By the same calculation as in the proof of Proposition~1 in the main text (with $c_F = (1-\alpha)/(1-\alpha+\beta)$, $c_{L,\textit{sig}} = 0$, and $c_{L,\textit{beta}} = \beta/(1-\alpha+\beta)$), the leader's expected payoff conditional on $s_L$ is
\[
    \E[u_L \mid s_L]
    = -\left(\frac{1-\alpha}{1-\alpha+\beta}\right)^{\!2}\tau_F^{-1}
      -\left(\frac{(1-\alpha)\beta}{1-\alpha+\beta}\right)^{\!2}\tau_L^{-1}
      -\left[\frac{(1-\alpha)\beta}{1-\alpha+\beta}(k_L - s_L) - b\right]^{2} .
\]

If $\beta = 0$, the expression reduces to $-\tau_F^{-1} - b^2$, which does not depend on $k_L$; hence $k_L(s_L)\equiv \overline{k}_L$ is an equilibrium.
Conversely, if $\beta \ne 0$, then only the last term depends on $k_L$ and is uniquely maximized by
\[
    k_L = s_L + \frac{1-\alpha+\beta}{(1-\alpha)\beta}\,b ,
\]
which is the FRE strategy of Proposition~1.
Every leader type with $s_L \ne \overline{k}_L - (1-\alpha+\beta)b/[(1-\alpha)\beta]$ therefore strictly gains by deviating from $\overline{k}_L$, so no pooling equilibrium exists when $\beta \ne 0$.

\subsection*{Proof of \zcref{prop:app_optimal_beta_P}}
The proof is essentially the same as the proof of Theorem~1. Under $u_L^P = -\int (k_i - \theta - b)^2$, the leader's FRE strategy is $k_L = s_L + \frac{1-\alpha+\beta}{\beta}b$ whenever $1-\alpha+\beta \ne 0$ and $\beta \ne 0$ (or $k_L = s_L$ when $b = \beta = 0$), which shifts each follower's action by $b$. The equilibrium objective is therefore
\begin{equation}
    \Pi^P(\alpha,\beta) = -c_F(\beta)^{2}\tau_{F}^{-1} - \bigl(1 - c_F(\beta)\bigr)^{2}\tau_{L}^{-1} - b^{2},
\end{equation}
where $c_F(\beta) \coloneq \frac{1-\alpha}{1-\alpha+\beta}w_{F}^{\beta} = \frac{(1-\alpha)\tau_{F}}{(1-\alpha+\beta)\tau_{F}+(1+\beta)\tau_{L}}$.
Since $-c_F^2\tau_F^{-1} - (1-c_F)^2\tau_L^{-1}$ is strictly concave in $c_F$ and uniquely maximized at $c_F = \gamma \coloneq \frac{\tau_F}{\tau_F+\tau_L}$, $\Pi^P(\alpha,\beta)$ is uniquely maximized across all cultures admitting a linear FRE at $c_F(\beta) = \gamma$, i.e., $\beta^P = -\frac{\alpha \tau_L}{\tau_F + \tau_L}$.

It remains to verify that $\beta^P$ admits an FRE even when $\alpha > 0$ and $1-\alpha+\beta^P \le 0$ (outside the sufficient condition $1+\beta > \max(0,\alpha)$ of \zcref{lem_app:follower_BR_general}). At $\beta = \beta^P$, each follower's payoff is strictly concave since $1+\beta^P = \frac{\tau_F+(1-\alpha)\tau_L}{\tau_F+\tau_L} > 0$, and it is straightforward to verify that the leader's strategy $k_L = s_L + \frac{1-\alpha+\beta^P}{\beta^P}b$ and the followers' strategy $k_i = \gamma s_i + (1-\gamma)\hat s_L + b$, where $\hat s_L = k_L - \frac{1-\alpha+\beta^P}{\beta^P}b$ is the inferred signal, form an FRE attaining $\Pi^P(\alpha,\beta^P)$.

\subsection*{Proof of \zcref{cor:app_leader_alt}}
The followers' best response is described by (5).
Rewrite this as $k_i = c_F s_i + c_{L,\textit{sig}} \E[s_L \mid k_L] + c_{L,\textit{beta}} k_L$, where
\begin{equation}
    c_F = \frac{1-\alpha}{1-\alpha+\beta}\frac{(1-\alpha+\beta)\tau_{F}}{(1-\alpha+\beta)\tau_{F}+(1+\beta)\tau_{L}},\;
    c_{L,\textit{sig}} = \frac{1-\alpha}{1-\alpha+\beta}\frac{(1+\beta)\tau_{L}}{(1-\alpha+\beta)\tau_{F}+(1+\beta)\tau_{L}},\;
    c_{L,\textit{beta}} = \frac{\beta}{1-\alpha+\beta}\,.
\end{equation}
Thus the first-order condition of the leader's problem becomes
\begin{align*}
    0 & = (1-\omega)\E\left[\int\left\{ (1-\alpha)(k_{i}-\theta)+\alpha(k_{i}-K)-b_{F}\right\} \mid s_{L}\right](1-\alpha)\frac{\partial k_{i}}{\partial k_{L}}\\
      & \quad + \omega\E\left[(1-\alpha)(k_{L}-\theta)+\alpha\{c_F(k_{L}-\theta)+c_{L,\textit{sig}}(k_{L}-\E[s_{L}\mid k_{L}])\}-b_{L}\mid s_{L}\right]\\
      & \qquad \times\left\{ (1-\alpha)+\alpha\left(1-\frac{\partial k_{i}}{\partial k_{L}}\right)\right\}.
\end{align*}
Solving this expression for $k_L$ gives $k_{L} = s_{L} + d_{L}$, where
\begin{equation}
    d_{L} = \frac{(1-\omega)(1-\alpha)(1-c_F)b_{F}+\omega\left\{ (1-\alpha)+\alpha c_F\right\} b_{L}}{(1-\omega)(1-\alpha)^{2}c_{L,\textit{beta}}(1-c_F)+\omega\left\{ (1-\alpha)+\alpha c_F\right\} (1-\alpha c_{L,\textit{beta}})}.
\end{equation}

The equilibrium fundamentals are thus
\begin{equation}\label{eq:app_leader_alt_obj}
    \Pi = -\left(\frac{1-\alpha}{1-\alpha+\beta}w_{F}^{\beta}\right)^{2}\tau_{F}^{-1}
    - (1-\alpha)^{2}\left(1-\frac{1-\alpha}{1-\alpha+\beta}w_{F}^{\beta}\right)^{2}\tau_{L}^{-1}
    - \left(\frac{(1-\alpha)\beta}{1-\alpha+\beta}\right)^{2}d_{L}^{2}.
\end{equation}
Compared with the fundamentals in the baseline model (A1), the only difference is that the third term now depends on $\beta$.
Let $\Pi_0(\beta)$ denote the sum of the first two terms of \eqref{eq:app_leader_alt_obj} (the unbiased baseline fundamentals) and let $\beta_0^* \coloneq \frac{\alpha}{1-\alpha}\frac{\tau_L}{\tau_F+\tau_L} > 0$ be its unique maximizer from Theorem~1.
Setting $b = b_F = b_L$ and substituting $c_F$ and $c_{L,\textit{beta}}$ into $d_{L}$ yields
\[
    \frac{(1-\alpha)\beta}{1-\alpha+\beta}\,d_{L} = b\,\phi(\beta),
    \qquad
    \phi(\beta) \coloneq \frac{\beta\left[\beta(\tau_F+\tau_L) + \omega\tau_F + \tau_L\right]}{D(\beta)},
\]
where $D(\beta) \coloneq \beta^2(\tau_F+\tau_L) + \beta\tau_L + \omega[(1+2\beta)\tau_F + (1+\beta)\tau_L]$, so \eqref{eq:app_leader_alt_obj} becomes $\Pi(\beta; b) = \Pi_0(\beta) - b^2 \phi(\beta)^2$.
Differentiating $\phi$ with respect to $\beta$ gives
\[
    \phi'(\beta) = \frac{\omega(\tau_F+\tau_L)\left[\beta(\beta+2)(\tau_F+\tau_L) + \omega\tau_F + \tau_L\right]}{D(\beta)^2}.
\]
For $\omega \in (0,1]$ and $\beta \ge 0$, both $D(\beta)$ and $\phi'(\beta)$ are strictly positive, with $\phi(0) = 0$ and $\phi(\beta) > 0$ for all $\beta > 0$.

I first restrict the search for a maximizer over feasible $\beta > -(1-\alpha)$ (from \zcref{lem_app:follower_BR_general}) to $(0, \beta_0^*]$.
At $\beta = 0$, $D(0) = \omega(\tau_F+\tau_L) > 0$, so the fully revealing equilibrium exists with $\phi(0) = 0$ and $\Pi(0; b) = \Pi_0(0)$.
By the proof of Theorem~1, $\Pi_0(\beta)$ is strictly increasing on $(-(1-\alpha), \beta_0^*]$ and strictly decreasing on $[\beta_0^*, \infty)$.
Hence, for every $\beta \in (-(1-\alpha), 0)$ that admits a fully revealing equilibrium, $\Pi(\beta; b) \le \Pi_0(\beta) < \Pi_0(0) = \Pi(0; b)$; and for every $\beta > \beta_0^*$, $\Pi_0(\beta) < \Pi_0(\beta_0^*)$ and $\phi(\beta) > \phi(\beta_0^*) > 0$, so $\Pi(\beta; b) < \Pi(\beta_0^*; b)$.
Thus every maximizer lies in the compact interval $[0, \beta_0^*]$, so at least one maximizer exists.
Moreover, $\frac{\partial \Pi}{\partial \beta}(0; b) = \Pi_0'(0) > 0$ (as $\phi(0) = 0$), so $\beta = 0$ cannot maximize $\Pi(\cdot; b)$; and when $b > 0$, $\frac{\partial \Pi}{\partial \beta}(\beta_0^*; b) = -2b^2\phi(\beta_0^*)\phi'(\beta_0^*) < 0$, so $\beta = \beta_0^*$ cannot maximize $\Pi(\cdot; b)$ either.
Every maximizer therefore lies in $(0, \beta_0^*]$, and strictly in $(0, \beta_0^*)$ whenever $b > 0$.

Now take any $b_2 > b_1 \ge 0$, and let $\beta_1 \in \argmax_\beta \Pi(\beta; b_1)$ and $\beta_2 \in \argmax_\beta \Pi(\beta; b_2)$.
By optimality, $\Pi(\beta_1; b_1) \ge \Pi(\beta_2; b_1)$ and $\Pi(\beta_2; b_2) \ge \Pi(\beta_1; b_2)$.
Adding these inequalities and canceling $\Pi_0(\beta_1)$ and $\Pi_0(\beta_2)$ gives
\[
    (b_2^2 - b_1^2)\left[\phi(\beta_1)^2 - \phi(\beta_2)^2\right] \ge 0.
\]
Since $b_2^2 > b_1^2$ and $\phi(\beta)^2$ is strictly increasing on $(0, \infty)$, it follows that $\beta_2 \le \beta_1$.
Finally, $\beta_2 = \beta_1$ is impossible: since $\beta_1 \in (0, \beta_0^*]$ is an interior maximizer of both $\Pi(\cdot; b_1)$ and $\Pi(\cdot; b_2)$ on $(-(1-\alpha), \infty)$, the first-order condition requires $\Pi_0'(\beta_1) = 2b_1^2\phi(\beta_1)\phi'(\beta_1) = 2b_2^2\phi(\beta_1)\phi'(\beta_1)$, contradicting $b_2 > b_1 \ge 0$ and $\phi(\beta_1)\phi'(\beta_1) > 0$.
Therefore $\beta_2 < \beta_1$.

\subsection*{Proof of Proposition~2}
Throughout, $\alpha \in (0,1)$ and $b = 0$ as maintained in Section~4 of the main text.

\step{Step 1. Relaxed Problem}
Fix $B > 0$.
\footnote{If $B = 0$, the budget constraint forces $k_{it} = k_{Lt}$ a.s., which places zero weight on $s_{it}$ and cannot match the baseline equilibrium under $\beta^*$.}
Take the leader's and other followers' period-$t$ strategies as given, depending only on period-$t$ realizations, and consider follower $i$'s relaxed problem in which the ex-post (pathwise) constraint is replaced by the ex-ante constraint
\begin{equation}\label{eq:app_budget_relaxed}
    \E\!\left[\frac{1}{T}\int_0^T (k_{it} - k_{Lt})^2\,dt\right] \le B.
\end{equation}
Any strategy feasible in the original problem satisfies \eqref{eq:app_budget_relaxed}.
Because the objective is strictly concave in $\{k_{it}\}_{t\in[0,T]}$ and \eqref{eq:app_budget_relaxed} is convex and strictly satisfied at $k_{it} = k_{Lt}$ for all $t$ (since $B > 0$), a strategy solves the relaxed problem if and only if there exists a multiplier $\lambda_i \ge 0$ such that it maximizes the Lagrangian
\begin{align*}
    \mathcal{L}_i
    &= -\E\!\left[\frac{1}{T}\int_0^T (k_{it} - A_t)^2\,dt\right]
      + \lambda_i\left(B - \E\!\left[\frac{1}{T}\int_0^T (k_{it} - k_{Lt})^2\,dt\right]\right) \\
    &= \lambda_i B
      + \frac{1}{T}\int_0^T \E\bigl[-(k_{it} - A_t)^2 - \lambda_i(k_{it} - k_{Lt})^2\bigr]\,dt
\end{align*}
and satisfies \eqref{eq:app_budget_relaxed} together with complementary slackness.

Since states and signals are independent across periods, in each period $t$, follower $i$ chooses $k_{it}$ to maximize
\[
    -\E_{it}\bigl[(k_{it} - A_t)^2\bigr] - \lambda_i(k_{it} - k_{Lt})^2,
\]
where $\E_{it}[\cdot] \coloneq \E[\cdot \mid s_{it}, k_{Lt}]$.
The first-order condition gives $k_{it} - k_{Lt} = \frac{1}{1+\lambda_i}\bigl(\E_{it}[A_t] - k_{Lt}\bigr)$.
By symmetry across followers, \eqref{eq:app_budget_relaxed} and complementary slackness uniquely pin down a common multiplier $\lambda_i = \lambda \ge 0$.

With a common $\lambda \ge 0$, every follower's period-$t$ objective coincides with the baseline follower payoff (1) at $\beta = \lambda$.
Thus each period-$t$ game is identical to the baseline model with $\beta = \lambda \ge 0$ and $b = 0$.
Because $1 + \lambda \ge 1 > \alpha$, \zcref{lem_app:follower_BR_general} (part~1) and Proposition~1 imply that in the FRE of each period $t$, the leader chooses $k_{Lt} = s_{Lt}$ and each follower's equilibrium strategy is
\begin{equation}\label{eq:app_budget_ki}
    k_{it} = c_F(\lambda)\,s_{it} + \bigl(1 - c_F(\lambda)\bigr)\,s_{Lt},
\end{equation}
where $c_F(\lambda) \coloneq \frac{1-\alpha}{1-\alpha+\lambda}\,w_F^\lambda$.

\step{Step 2. Equilibrium for a Given Budget $B$}
Define $V \coloneq \var(\varepsilon_{it} - \varepsilon_{Lt}) = \tau_F^{-1} + \tau_L^{-1}$.
By \eqref{eq:app_budget_ki}, $k_{it} - k_{Lt} = c_F(\lambda)(\varepsilon_{it} - \varepsilon_{Lt})$, so the left-hand side of \eqref{eq:app_budget_relaxed} equals $c_F(\lambda)^2 V$.
By \eqref{eq:app_budget_relaxed} and complementary slackness, $\lambda \ge 0$ must satisfy $c_F(\lambda)^2 V \le B$ and $\lambda\bigl(B - c_F(\lambda)^2 V\bigr) = 0$:
if $B \ge (w_F^0)^2 V$, then $\lambda = 0$ is the unique solution, so $c_F = w_F^0$;
if $0 < B < (w_F^0)^2 V$, then the constraint binds and there is a unique $\lambda > 0$ solving $c_F(\lambda)^2 V = B$, so $c_F = \sqrt{B/V}$.
Together with the degenerate case $B = 0$ (which gives $c_F = 0$), for every $B \ge 0$, the unique equilibrium weight on $s_{it}$ in the relaxed game is
\begin{equation}\label{eq:app_budget_cF_sol}
    c_F = \min\left\{w_F^0,\, \sqrt{\frac{B}{V}}\right\}.
\end{equation}

To return to the original problem, observe that $\frac{1}{T}\int_0^T (\varepsilon_{it} - \varepsilon_{Lt})^2\,dt = V$ a.s. by the law of large numbers.
Therefore
\[
    \frac{1}{T}\int_0^T (k_{it} - k_{Lt})^2\,dt
    = c_F^2\frac{1}{T}\int_0^T (\varepsilon_{it} - \varepsilon_{Lt})^2\,dt
    = c_F^2 V
    = \min\bigl\{(w_F^0)^2 V,\, B\bigr\} \le B \quad \text{a.s.}
\]
This shows that each follower's optimal strategy in the relaxed problem is feasible in the original problem, and hence is also the best response in the original problem.

\step{Step 3. Optimal Budget and Uniqueness}
By Corollary~1, in the baseline model under the optimal culture $\beta^*$ (with $b = 0$), each follower's equilibrium action is $k_i = w_F^\fb s_i + (1 - w_F^\fb) s_L$, where $w_F^\fb = \frac{(1-\alpha)^2\tau_F}{(1-\alpha)^2\tau_F + \tau_L}$; equivalently, $c_F(\beta^*) = w_F^\fb$.
From \eqref{eq:app_budget_cF_sol}, the equilibrium weight $c_F = \min\{w_F^0, \sqrt{B/V}\}$ equals $w_F^\fb$ if and only if
\[
    \sqrt{\frac{B}{V}} = w_F^\fb
    \iff
    B = B^* \coloneq (w_F^\fb)^2 V
      = \left(\frac{(1-\alpha)^2\tau_F}{(1-\alpha)^2\tau_F + \tau_L}\right)^{\!2}\left(\tau_F^{-1} + \tau_L^{-1}\right).
\]
Setting $B = B^*$ yields $c_F = \min\{w_F^0, w_F^\fb\} = w_F^\fb$, whereas any $B < B^*$ gives $c_F = \sqrt{B/V} < w_F^\fb$ and any $B > B^*$ gives $c_F = \min\{w_F^0, \sqrt{B/V}\} > w_F^\fb$.
Therefore, $B^*$ is the unique budget under which the followers' equilibrium actions coincide with those in the baseline model under $\beta^*$.
Moreover, since $c_F(\lambda)$ is strictly decreasing in $\lambda$ and $c_F(\beta^*) = w_F^\fb$, the equilibrium shadow price at $B^*$ is $\lambda^* = \beta^*$.
Finally, by (3) and Corollary~1, $B^*$ is also the unique budget that maximizes the average fundamentals $\E\bigl[\frac{1}{T}\int_0^T \Pi_t\,dt\bigr]$.

\subsection*{Proof of Proposition~3}
Observe that the condition for the followers' payoff improvement is
\begin{equation}\label{eq:improve_cdn}
    U(\beta^*) \ge U(0) \iff  \E\left[(k_i-A)^2; 0 \right] - \E\left[(k_i-A)^2; \beta^*\right] \ge \beta^* \E\left[(k_i-k_L)^2; \beta^* \right].
\end{equation}
Each term of the expression \eqref{eq:improve_cdn} is given by
\begin{equation}
    \E[-(k_i-A)^2; 0] = -\frac{(1-\alpha)^2 (\tau_F+\tau_L)}{((1-\alpha)\tau_F + \tau_L)^2}, \quad \E[-(k_i-A)^2; \beta^*] = -\frac{(1-\alpha)^2}{(1-\alpha)^2\tau_F + \tau_L},
\end{equation}
and
\begin{align*}
    \beta^{*}\E[-(k_{i}-k_{L})^{2};\beta^{*}] & =-\beta^{*}\left(\frac{1-\alpha}{1-\alpha+\beta^{*}}w_{F}^{\beta^{*}}\right)^{2}(\tau_{F}^{-1}+\tau_{L}^{-1})=-\frac{(1-\alpha)^{3}\alpha\tau_{F}}{((1-\alpha)^{2}\tau_{F}+\tau_{L})^{2}}.
\end{align*}
Using these expressions,
    \begin{align*}
        \E & \left[(k_{i}-A)^{2};0\right]-\E\left[(k_{i}-A)^{2};\beta^{*}\right]-\beta^{*}\E\left[(k_{i}-k_{L})^{2};\beta^{*}\right]\\
            & =\frac{(1-\alpha)^{2}}{\tau_{F}+\tau_{L}}\left[\frac{1}{(\gamma_{L}+(1-\alpha)\gamma_{F})^{2}}-\frac{1}{(1-\alpha)^{2}\gamma_{F}+\gamma_{L}}-\frac{(1-\alpha)\alpha\gamma_{F}}{((1-\alpha)^{2}\gamma_{F}+\gamma_{L})^{2}}\right],
    \end{align*}
where $\gamma_F=\tau_F/(\tau_F+ \tau_L)$ and $\gamma_L=1-\gamma_F$.
After some algebra, the condition for this expression to be positive is equivalent to $\alpha\in(1/2,1)\text{ and }\gamma_F< \overline{\gamma}_F(\alpha),$
where
    \begin{equation}
        \overline{\gamma}_F (\alpha)\coloneq 2-\frac{1+\alpha^{2}}{2\alpha}-\frac{1-\alpha}{2\alpha}\sqrt{(5-\alpha)(1-\alpha)}.
    \end{equation}
This increases monotonically from $0$ to $1$ as $\alpha$ rises from $1/2$ to $1$.

\subsection*{Proof of Lemma~2 and Proposition~4}
Throughout, I assume $\alpha \in (0,1)$ and $b = 0$ as maintained in Section 4.
First, I prove Lemma~2 for $\beta \ge 0$.
Observe that
    \begin{equation}
        \frac{\partial \Pi}{\partial \tau_F} = \frac{(1-\alpha)^{2}g_F(\tau_{F},\beta)}{((1-\alpha+\beta)\tau_{F}+(1+\beta)\tau_{L})^{3}},
    \end{equation}
where
    \begin{equation}\label{eq:app_value_of_private_info}
        g_F(\tau_{F},\beta)=\tau_{L}(1+\beta)\left\{ 1-2\alpha+2\beta(1-\alpha)\right\} +\tau_{F}\left\{ -\alpha(1+2\beta(1+\beta))+(1+\beta)(1+2\beta)\right\} .
    \end{equation}
The function $g_F$ is linear in $\tau_F$, and the coefficient on $\tau_F$ in $g_F$ is always positive.
The expression \eqref{eq:app_value_of_private_info} combined with $\psi =\frac{1+2\beta}{2(1+\beta)}$ gives \textup{(11)} in the main text.
Furthermore, the effect of $\tau_L$ on $\Pi$ is
    \begin{equation}
        \frac{\partial \Pi}{\partial \tau_L} = \frac{(1-\alpha)^{2}g_{L}(\tau_{L})}{\tau_{L}^{2}((1-\alpha+\beta)\tau_{F}+(1+\beta)\tau_{L})^{3}},
    \end{equation}
where
    \begin{equation}
        g_L(\tau_L)=(1+\beta)^{3}\tau_{L}^{3}+\beta^{2}(1-\alpha+\beta)\tau_{F}^{3}+(1+\beta)\left\{ 3\beta^{2}\tau_{F}+(1+\alpha+(2+\alpha)\beta+3\beta^{2})\tau_{L}\right\} \tau_{F}\tau_{L}.
    \end{equation}
The function $g_L$ is positive, so $\Pi$ is increasing in $\tau_L$. This completes the proof of Lemma 2.

\addtolength{\abovedisplayskip}{-4pt}
\addtolength{\belowdisplayskip}{-4pt}
I now prove Proposition~4.
Set $\beta^R \coloneq \beta^*(\tauFl,\tauLl) > 0$.
First, since $\beta^R > 0$, part~1 of Lemma~2 implies that $\Pi(\alpha,\beta^R,\tau_F,\tau_L) \ge \Pi(\alpha,\beta^R,\tau_F,\tauLl)$ for all $(\tau_F,\tau_L) \in [\tauFl,\tauFh] \times [\tauLl,\tauLh]$.
Second, consider \eqref{eq:app_value_of_private_info} at $\tau_L = \tauLl$ and $\beta = \beta^R$.
At $\tau_F = \tauFl$, since $\beta^R$ maximizes $\Pi(\alpha,\beta,\tauFl,\tauLl)$ over $\beta$ and $\Pi(\alpha,\beta^*(\tau_F,\tauLl),\tau_F,\tauLl) = -(1-\alpha)^2/((1-\alpha)^2\tau_F+\tauLl)$ by Corollary~1, the envelope theorem yields
\[
    \frac{\partial \Pi}{\partial \tau_F}(\alpha,\beta^R,\tauFl,\tauLl)
    = \frac{(1-\alpha)^4}{\left((1-\alpha)^2\tauFl+\tauLl\right)^2} > 0,
\]
so $g_F(\tauFl,\beta^R) > 0$ at $\tau_L = \tauLl$.
Since the coefficient on $\tau_F$ in $g_F(\tau_F,\beta^R)$ is positive, $g_F(\tau_F,\beta^R)$ is increasing in $\tau_F$, and thus $g_F(\tau_F,\beta^R) > 0$ and $\frac{\partial \Pi}{\partial \tau_F}(\alpha,\beta^R,\tau_F,\tauLl) > 0$ for all $\tau_F \in [\tauFl,\tauFh]$.
Therefore, $\Pi(\alpha,\beta^R,\tau_F,\tauLl) \ge \Pi(\alpha,\beta^R,\tauFl,\tauLl)$ for all $\tau_F \in [\tauFl,\tauFh]$.
Combining these two inequalities shows that
\[
    \min_{(\tau_F,\tau_L)\in [\tauFl,\tauFh]\times [\tauLl,\tauLh]} \Pi(\alpha,\beta^R,\tau_F,\tau_L)
    = \Pi(\alpha,\beta^R,\tauFl,\tauLl).
\]
Finally, for any other feasible $\beta \ne \beta^R$,
\begin{align*}
    \min_{(\tau_F,\tau_L)\in [\tauFl,\tauFh]\times [\tauLl,\tauLh]} \Pi(\alpha,\beta,\tau_F,\tau_L)
    &\le \Pi(\alpha,\beta,\tauFl,\tauLl) \\
    &< \Pi(\alpha,\beta^R,\tauFl,\tauLl)
    = \min_{(\tau_F,\tau_L)\in [\tauFl,\tauFh]\times [\tauLl,\tauLh]} \Pi(\alpha,\beta^R,\tau_F,\tau_L),
\end{align*}
where the strict inequality holds because $\beta^R$ uniquely maximizes $\Pi(\alpha,\beta,\tauFl,\tauLl)$ by Theorem~1.
Hence $\beta^R$ uniquely solves (10).

\clearpage

\begin{singlespacing}
    \bibliographystyle{econ-aea}
    \bibliography{Leadership}
\end{singlespacing}